\documentclass[reprint,amsmath,amssymb,aps]{revtex4-2}

\usepackage{graphicx}
\usepackage{bm}
\usepackage{xurl}
\usepackage{hyperref}
\usepackage{xcolor}
\usepackage{float}

\hypersetup{
    colorlinks,
    linkcolor={blue!70!black},
    citecolor={blue!70!black},
    urlcolor={blue!70!black}
}

\newcommand{\mvec}[1]{\mathbf{#1}}
\newcommand{\sgrad}{\nabla}

\begin{document}

\title{Learning Emergent Many-Body Defect Interactions through Equivariant Graph Neural Networks}
\author{Samuel Z Khiangte}
\email{samuelk@iisc.ac.in}

\author{Soumyadeep Mondal}
\email{msoumyadeep@iisc.ac.in}

\author{Sumantra Sarkar}
\email{sumantra@iisc.ac.in}

\affiliation{
    Department of Physics,
    Indian Institute of Science,
    Bengaluru, Karnataka 560012, India
}


\begin{abstract}

Topological defects govern the collective dynamics in active systems and are commonly described as particles with pairwise interactions, as in passive systems. Here we test this description in a modeled 2D contractile polar active system where polarity is coupled with the conserved concentration field. The model shows anomalously slower coarsening than its equilibrium counterpart. We train  $\mathcal{O}(2)$-equivariant graph neural networks and track defect trajectories to predict the force law, either as a sum of two-body or many-body interactions. We used the XY model as a control where two-body interaction is sufficient to describe the defect coarsening behavior. In the 2D contractile polar active fluid, the two-body interaction network is insufficient to describe the defect configurations and the spatial correlations that the many-body networks recover. The learned attraction between outward asters and saddles is short-ranged and weakens with increasing contractility. Perturbing the local concentration near the inward aster as input in the trained network suggests that the concentration halo repels nearby saddles.
Our results show that many-body effects beyond pair interactions are necessary to understand the many-defect state at long times.
\end{abstract}

\maketitle

\section{Introduction}
Topological defects are fundamental organizing degrees of freedom in active materials and play a central role in determining their collective dynamics~\cite{marchetti2013,shankar2022,bowick2022}. In active nematics, half-integer disclinations acquire autonomous motility through the coupling of orientational distortions to active stresses and drive persistent spatiotemporally chaotic flows~\cite{sanchez2012,decamp2015,doostmohammadi2018}. These defects also act as localized centers of mechanical stress and cellular rearrangements that regulate cell extrusion and accumulation as well as multilayer formation in epithelial tissues, neural progenitor cultures and bacterial colonies~\cite{saw2017,kawaguchi2017,copenhagen2021}. Similarly, integer-charge defects such as asters, vortices and spirals govern the self-organization of motor--filament assemblies~\cite{nedelec1997,surrey2001,kruse2004} and the cellular actin cortex~\cite{gowrishankar2012,koster2016}. They also emerge as organizing centers of tissue morphogenesis~\cite{maroudas2021,guillamat2022,angheluta2026}. The separation between microscopic relaxation timescales and the slower collective evolution of defects motivates an effective description of these systems in terms of interacting quasiparticles. Within this framework the large-scale dynamics is controlled by defect motion and their mutual interactions. Understanding the effective interactions between defects is therefore essential for establishing a predictive theory of defect-mediated dynamics in active matter.
For passive two-dimensional systems, this account is well established. In
the XY model, and in nematics with a single elastic constant, the far fields
of the defects superpose linearly, so that defects with charges $q_i$ and
$q_j$ at a distance $r_{ij}$ interact through a pairwise, Coulomb-like force,~$\propto q_i q_j/r_{ij}$~\cite{kosterlitz1973,ambegaokar1980dynamics}. A
moving defect drags its far field along, which gives it a mobility
$\mu \propto 1/\ln(R/R_\mathrm{core})$, where $R_\mathrm{core}$ is the core size and $R$ the size of the
dragged region~\cite{neu1990,rodriguez1991,pismen1999vortices}. During
coarsening, $R$ is cut off by the neighboring defects. Yurke
\textit{et al.}~\cite{yurke1993} showed that a Coulomb gas with this
mean-field mobility quantitatively accounts for the decay of the defect
density, $\rho(t) \sim\ln t/t$, after a quench, a picture supported by
experiments on liquid-crystal films~\cite{pargellis1994} and by later
analyses of the logarithmic corrections~\cite{bray1994,bray2000}. Elastic
anisotropy, defect orientation and backflow modify these interactions in
liquid crystals~\cite{toth2002,vromans2016,tang2017,cortese2018}, but in
XY-like systems the cutoff of the mobility is the only collective ingredient
needed to describe coarsening: to a good approximation, the defect dynamics
is pairwise.

Activity changes this picture in two ways. First, it adds one-body terms,
such as the self-propulsion of the $+1/2$ disclination in active nematics, whose speed is tied to how activity deforms the defect~\cite{lamontagna2026}.
Defect-level models that combine this self-propulsion with passive Coulomb
interactions and noise account for defect unbinding, proliferation and
active
turbulence~\cite{giomi2013defect,giomi2014,giomi2015,shankar2018defect,shankar2019}.
Second, activity can change the interactions themselves. Active flows make
the velocity of a defect depend on the flows generated by its
neighbors~\cite{angheluta2021}, active currents couple orientational
distortions, and hence defects, to density~\cite{mishra2006}, and reducing
active nematic hydrodynamics to the defect coordinates yields a collective
mobility together with non-central and non-reciprocal
interactions~\cite{vafa2020}. In XY-type models self-driven and
non-reciprocal couplings make defects superdiffusive, unbind them and propel
them along preferred directions~\cite{rouzaire2021,loos2023}. In
non-reciprocal lattice XY models, the interaction between $\pm1$ defects also
becomes strongly anisotropic with respect to the ordering direction, and in
some configurations the two members of a pair are shielded from each other,
which delays their annihilation~\cite{popli2025,puitandy2026topology}. In polar flocks,
self-advection and density gradients attach orientational walls to $-1$
defects~\cite{chardac2021}, and in active polar fluids, full-integer defects
generate flows and behave as extended particles that scatter and
merge~\cite{elgeti2011,husain2017,ronning2023}. In all these cases, each
defect is surrounded by flows, density halos or walls that extend to its
neighbors. Whether the motion of such defects can still be described by
pair interactions alone has not been tested directly.

Here we address this question in a minimal model of a contractile polar
fluid~\cite{gowrishankar2016}, motivated by actomyosin asters in the cell
cortex~\cite{gowrishankar2012,koster2016}. A polarization field $\mathbf p$
aligns with the gradient of a conserved concentration field $c$, with a
strength set by the contractility $\zeta$, while $c$ is advected along
$\mathbf p$ with speed $v_0$ and diffuses with diffusion constant $D$. This
feedback destabilizes the uniform ordered state and produces a dense pattern
of $\pm1$ defects of three species: inward-pointing asters (in-asters),
which collect material into halos of size $\ell_c=D/v_0$; outward-pointing
asters (out-asters), which are depleted of material; and $-1$ saddles. In
earlier work~\cite{mondal2025}, we found that this pattern coarsens
anomalously slowly compared with the passive XY model, and we conjectured
that activity screens the interactions between the defects;
Fig.~\ref{fig:coarsening} shows this slow coarsening for the parameters used
here. Testing the conjecture faces two difficulties. First, the coarsening
rate is a single collective observable: it cannot tell whether the defects
interact more weakly, are arranged differently, or interact in a way that a
sum of pair interactions cannot describe. Second, the defect spacing during
coarsening is comparable to the halo size, so no pair of defects is ever
isolated: each defect moves in the fields of several neighbors at once, and
an analysis of isolated pairs cannot capture how this neighborhood modifies
the interaction.

Determining defect interactions in such a crowded environment poses an
inverse problem. Given the trajectories of interacting defects, can we infer
the rules that govern their motion without assuming a particular form of the
interactions? Machine learning has recently emerged as a useful tool for
such problems in active matter~\cite{cichos2020}. Previous studies have
used data-driven approaches to infer interactions between material
particles~\cite{bruckner2021,ruizgarcia2024,PhysRevResearch.7.023075} and to reconstruct continuum
equations that govern collective
dynamics~\cite{colen2021,zhou2021,joshi2022,supekar2023}. Here, we use
machine learning to investigate the effective interactions between
topological defects, which, unlike material particles, are spatially
extended excitations of an underlying field. A central question is whether the motion of a defect can be understood as
the sum of independent contributions from its neighbors. In a pairwise
description, the contribution of one defect to the motion of another depends
only on the properties of the two defects and their relative positions. In a
many-body description, this contribution can also depend on the positions
and properties of the surrounding defects. Such a dependence may arise
naturally in active systems, where each defect generates distortions of the
polarization and concentration fields that extend over distances comparable
to the mean defect separation. To distinguish between these possibilities, we employ graph neural networks
(GNNs)~\cite{battaglia2016,gilmer2017,battaglia2018}. A graph provides a
convenient representation of a defect configuration, with each defect
represented by a node and neighboring defects connected by edges. The
network learns a rule that maps the positions and properties of neighboring
defects to the velocity of a given defect. By restricting the mathematical
structure of this rule, we construct two classes of models. In the first,
the velocity of a defect is expressed as a sum of independent pairwise
contributions. In the second, the velocity can depend jointly on the
arrangement of several neighboring defects. Comparing these two
descriptions allows us to investigate whether pairwise interactions are
sufficient to reproduce the collective dynamics of defects.

We first test our approach on the passive XY model, where defects interact
through Coulomb-like elastic forces~\cite{yurke1993}. Despite the collective
dependence of defect mobility on the mean defect spacing, an effective
pairwise description reproduces the coarsening kinetics and spatial
correlations of defects nearly as well as the many-body description. This
establishes a passive reference against which the importance of many-body
effects in the active system can be assessed.

The situation is markedly different in the contractile polar active system.
Although the pairwise model approximately reproduces the total defect
density over intermediate times, it fails to capture their relative
populations and spatial organization. In particular, it does not reproduce
the reduction in the approach speed of outward asters towards saddles in
crowded environments. The many-body model captures this effect and
consequently provides a more accurate description of the collective defect
dynamics.

Having established the limitations of a pairwise description, we
investigate how activity modifies the effective interactions between
defects. The inferred attraction between asters and saddles is short-ranged
compared with that in the passive XY model and weakens with increasing
contractility. For inward asters, this weakening is particularly sensitive
to the local concentration. Since the trajectories determine the product of
defect mobility and force, rather than these quantities independently, we
refer to the inferred velocity contributions as effective interactions. To understand the physical origin of the concentration dependence, we
propose that the concentration halo surrounding an inward aster acts as a
spatially varying aligning field for the polarization. The topological
winding of a neighboring saddle can then become concentrated into a narrow
angular distortion extending away from the aster. The tension associated
with this distortion produces an outward force on the saddle that opposes
its elastic attraction towards the aster. Perturbations of the
concentration in the trained networks and independent force measurements in
the continuum model support this proposed mechanism.

Together, our results demonstrate that reproducing the coarsening rate alone
is insufficient to establish the validity of a defect-level description. In
the contractile polar active system, an effective central pairwise
description fails to reproduce the relative populations and spatial
organization of defects, highlighting the importance of their collective
environment. More generally, our approach provides a means of testing the
validity of effective quasiparticle descriptions in nonequilibrium systems
directly from trajectory data. 

The paper is organized as follows. Section~\ref{sec:model} introduces the
passive XY model and the contractile polar fluid and characterizes their
coarsening. Section~\ref{sec:methods} describes the graph neural networks
and a model-free regression of pair kernels. Section~\ref{sec:xy} validates
the approach on the XY model, Sec.~\ref{sec:active} compares the two-body
and many-body descriptions of the active fluid, Sec.~\ref{sec:pairlaws}
analyzes the effective pair interactions and their dependence on
contractility and concentration, and Sec.~\ref{sec:mechanism} discusses a
possible mechanism. We discuss the results and the limitations in Sec.~\ref{sec:discussion}. The details of the control tests and the methods are described in the appendices.
\section{Model}
\label{sec:model}
\paragraph{Passive Control:} We used Time Dependent Ginzburg-Landau (TDGL) Model with a vector order parameter $\mvec{n} = (n_x,n_y)$ as passive control described in~\cite{yurke1993}
\begin{equation}
    \partial_t \mvec{n} = -\frac{d\mathcal{F}}{d\mvec{n}} +\mvec{\eta}
\end{equation}
Where $\mathcal{F} = \int dv \left[\frac{1}{4}(\mvec {n}^2 -1)^2 + \frac{\kappa}{2}(\sgrad \mvec{n})^2\right]$ and $\mvec{\eta}$ is the Gaussian white noise.
The discretized version of TDGL is given by\cite{yurke1993},
\begin{equation}
\phi_i({t+\Delta t})=\phi_i(t)-\Delta t\Big[\eta_i(t)+\frac{\kappa}{\gamma}
\sum_{j\in\mathcal N_8(i)}\sin(\phi_i(t)-\phi_j(t))\Big].
\label{eq:yurke_dyn}
\end{equation}
where, $\phi_i$ is the phase at each lattice site $i$. We use the same parameterization as used in \cite{yurke1993}. The equation is simulated on a periodic $1024^2$ lattice with eight equally coupled neighbors. We use
$\kappa=\gamma=1$ and $\Delta t=0.05$. Time is $t=(\text{number of iterations (N)})\times\Delta t$. The noise
$\eta_i(t)=2\pi c_L r_i$ consists of random number $r_i$ uniform on $(-\tfrac12,\tfrac12)$ and
$c_L=2$. 
Defects interact
through a pairwise Coulomb force $\propto q_iq_j/r_{ij}$. Their mobility
$\mu\propto1/\ln(R/R_\mathrm{core})$ is cut off at the mean defect spacing $R$, which gives
the logarithmically corrected coarsening law
$\rho/[\ln(\rho_c/\rho)-1]=K/t$ with $\rho_c=1/R_\mathrm{core}^2$~\cite{yurke1993}. The only expected many-body ingredient is
thus a mean-field mobility, so a central pair force multiplied by $\mu(t)$ or
$\mu(\rho)$ should reproduce the coarsening. Training uses 32 seeds and validation uses 4.
The particle simulations start from 30 further seeds that are not used in training or validation.

\begin{figure}[t]
  \centering
  \includegraphics[width=\columnwidth]{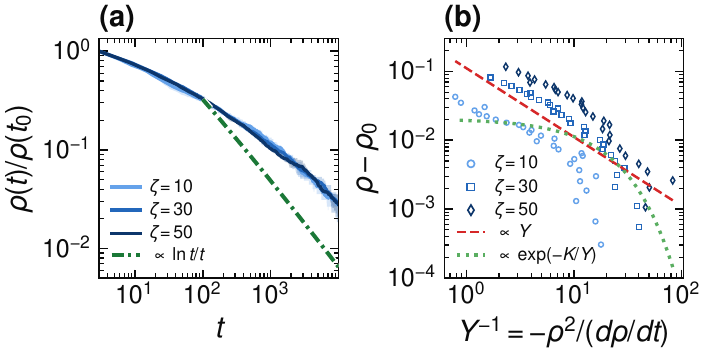}
  \caption{Coarsening of the defects in the active polar model at $\zeta$ = 10, 30 and 50.
  (a) Defect density $\rho(t)$, normalized by its value $\rho(t_0)$ at the first stored frame ($t_0=3$), against $t$. Lines: mean over seeds; bands: range of the seeds. Green dash-dot line: passive XY law $\rho\propto\ln t/t$, matched to the mean curve at $t=100$. (b)  The coarsening kinetics shows a power-law decay rather than an exponential decay with $Y$, as proposed in \cite{mondal2025}, which shows the difference between the equilibrium and the active process.}
 
  
  \label{fig:coarsening}
\end{figure}

\paragraph{Contractile polar matter:}
The polar field $\mathbf{p}$ and the concentration $c$ for a modeled 2D active system are given by~\cite{gowrishankar2016,mondal2025}
\begin{equation}
    \partial_t \mathbf{p} + \lambda (\bf{p}\cdot \bf{\nabla})\bf{p} = K \nabla^2\mathbf{p} + \alpha(1-|\mathbf{p}|^2)\mathbf{p} + \zeta\nabla c
    \label{eq:polarization}
\end{equation}
\begin{equation}
    \partial_t c = -\nabla\!\cdot\!(v_0 c\,\mathbf{p} - D\nabla c)
    \label{eq:concentration}
\end{equation}
with $\lambda =0 ,K=D=2.5$, $\alpha=100$, $v_0=1$, $\bar c=1.05$ with a box $L=100$ and grid spacing  $\Delta x=0.1$. 
We investigate the system with a range of contractility from $\zeta=10$ to
$50$, with 10 independent runs (seeds) at each $\zeta$. Nine seeds are used
to train the networks, and the tenth is held out and never used in training.
In addition, all seeds at $\zeta = 17$ are excluded from training.
For the pair-kernel fits at low contractility, a second set of runs at $\zeta\le5$ (five seeds each) stores a frame every $0.06$ time units.
Topological defects with their charge and configurations are detected in every frame, and subsequent defect coordinates are linked into tracks by solving a linear assignment problem between consecutive frames~\cite{jaqaman2008}, with the periodic distance as cost. Each defect is defined by a position, configuration, and the local concentration around it.
Figure~\ref{fig:coarsening}(a) shows the defect density $\rho=N/L^2$,
normalized by its value $\rho(t_0)$ at the first stored frame, for different
contractilities $\zeta$. Although contractility affects the initial defect
density, the normalized curves collapse, indicating similar relative
coarsening at equal times. However, at late times, the density decays much
more slowly than the passive XY prediction $\rho\propto\ln t/t$. By $t=10^4$, the
measured density is about 4.5 times larger than predicted. A comparison at
fixed defect densities (Appendix~\ref{app:chain}) further shows that
annihilation slows with increasing $\zeta$ at comparable defect densities.

To characterize the coarsening kinetics, we define the effective
annihilation rate $Y\equiv-\rho^{-2}\,d\rho/dt$. In the passive XY model,
oppositely charged defects annihilate in pairs, giving a loss rate
proportional to $\rho^2$. The vortex drag increases logarithmically with
the mean defect spacing $\rho^{-1/2}$, leading to
\begin{equation}
    \frac{1}{\rho^{2}}\frac{d\rho}{dt}
    = -\frac{K_Y}{\ln(\rho_c/\rho)},
    \label{eq:yurke}
\end{equation}
where $K_Y$ is a constant and $\rho_c$ is set by the defect core size.
This gives $Y=K_Y/\ln(\rho_c/\rho)$, or equivalently
$\rho=\rho_c\exp(-K_Y/Y)$.

Figure~\ref{fig:coarsening}(b) compares this passive prediction with the
active system. Following Ref.~\cite{mondal2025}, we plot the shifted density
$\rho-\rho_0$ against $Y^{-1}$, where $\rho_0$ is the minimum density
reached. Since coarsening continues up to $t=10^4$,
$\rho_0$ is a reference offset rather than a steady-state density. The
data are closer to the power law $\rho-\rho_0\propto Y$ (dashed) than to
the passive exponential form $\exp(-K_Y/Y)$ (dotted). The slow late-time decay in Fig.~\ref{fig:coarsening}(a)
provides clearer evidence of this deviation. 

\section{Methods}
\label{sec:methods}

\subsection{Graph Neural Network Architecture}
\begin{figure*}[t]
  \centering
  \includegraphics[width=\textwidth]{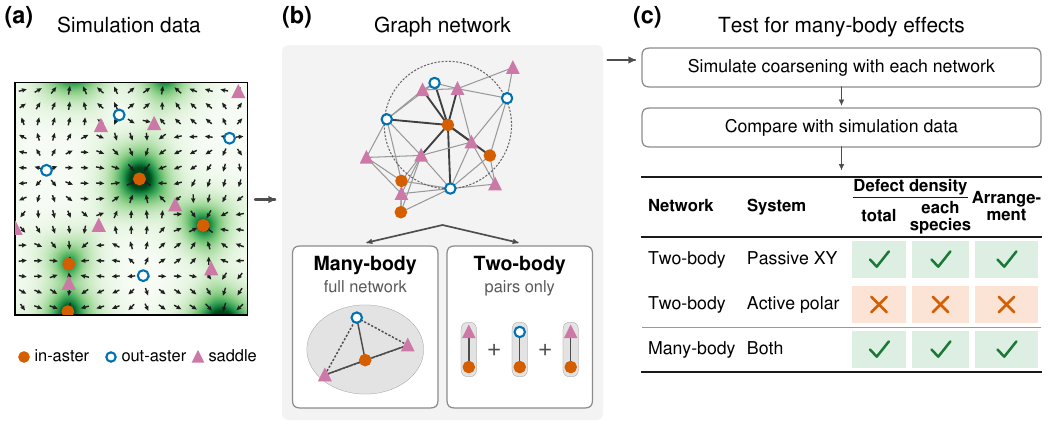}
  \caption{\textbf{Do pair forces alone reproduce defect coarsening?}
(a)~Active polar fluid at $\zeta=30$, $t=100$ ($24\times24$ window):
concentration $c$ (green) and polarization $\mathbf{p}$ (arrows); filled
circles, in-asters; open circles, out-asters; triangles, saddles.
(b)~Defects are graph nodes, joined by edges within the cutoff $r_c$
(dashed circle). In the many-body network, the force on a defect depends on
its whole neighborhood; in the two-body network, it is a sum of pair terms.
(c)~Each network re-simulates coarsening and is compared with the data on
total defect density, species densities and $g(r)$ (tick, pass; cross, fail).
The two-body network passes for the XY model. For the
active fluid, it matches the total density only for $t\le2000$  and fails the species densities and $g(r)$. The
many-body network passes in both systems.}
  \label{fig:pipeline}
\end{figure*}

In order to infer the interactions of the topological defects in the contractile polar fluid of
Eqs.~\eqref{eq:polarization} and \eqref{eq:concentration} during coarsening, we must use data from crowded many-body configurations in which essentially no pair of defects is isolated from the influence of a third defect. Therefore, we use a graph neural network (GNN)~\cite{battaglia2016,gilmer2017} trained on tracked defect trajectories (Fig.~\ref{fig:pipeline}).

At any point in time, a graph represents the defect configuration of the
system. The defects are the nodes of the graph, and edges connect each
defect to its nearest neighbors within a cutoff distance $r_c$. Thus, the
network defined on the graph is local, and it is insensitive to the labels
of the defects. Furthermore, the number of nodes in the graph can change as
defects annihilate, but this does not affect the network.
The objective of the network is to learn a rule that
determines the velocity of a defect from the positions and properties of
its neighbors. For each neighboring defect, the network constructs an
intermediate quantity that depends on the relative position and the
properties of the two connected defects. In the terminology of graph
neural networks, this quantity is referred to as a message.
In the pairwise model, the contributions from neighboring
defects are calculated independently and summed to obtain the velocity of
the central defect,
\begin{equation}
\dot{\mathbf x}_i=\mu_{s_i}(t)\sum_j f_{s_is_j}(r_{ij};c_i,c_j,\zeta)\,
\hat{\mathbf r}_{ij},
\label{eq:twobody}
\end{equation}
where $f_{s_is_j}$ is a central pair term that need not be reciprocal
($f_{s_is_j}\neq f_{s_js_i}$ in general) and $\mu_s(t)$ is the species mobility
of Appendix~\ref{app:network}. This construction is analogous to a conventional
particle model in which the total force is a superposition of pairwise
forces, except that the functional form of each contribution is inferred
from the observed trajectories. In the many-body model, the information
received from different neighbors can be combined before the velocity is
predicted. Consequently, the contribution of a given neighbor is no longer
independent of the presence of other defects, and the predicted motion can
depend on the relative arrangement of three or more defects. By training
these two models on the same defect trajectories, we investigate whether a
collective dependence on the local defect configuration improves the
description of the observed dynamics.

The cutoff must be longer than the typical distance between
interacting defects, but a longer cutoff adds edges that carry little
information and makes the training more difficult. We select $r_c$ by the
same re-simulation tests that we use to evaluate the networks
(Sec.~\ref{sec:resim}). For the many-body network, $r_c=10$ gives the
smallest defect-density error. The many-body
network repeats the construction of messages in two successive layers, so
each defect receives information from distances up to $2r_c=20$. The
two-body network has only one layer, so we give it the cutoff $r_c=20$. Its range is then the same as the range $2r_c$ of the many-body GNN. In order to isolate the contribution of a single edge to the velocity of a
given defect, we define an effective pair law, which can be used to recover
effective forces from learned simulators~\cite{cranmer2020,lemos2023}. The
architecture of the network is given in detail in
Appendix~\ref{app:network}.

The equations of motion~\eqref{eq:polarization},\eqref{eq:concentration} contain no preferred direction and no chirality, so the defect dynamics are invariant under rotations and reflections of the plane. If a defect configuration is rotated, all defect velocities must rotate with it. A generic GNN does not have this property by construction and must learn it from the data, which costs training efficiency ~\cite{batzner2022,satorras2021} and can leave orientational artifacts in the learned forces~\cite{wang2021symmetry}. We therefore use MACE~\cite{batatia2022}, an equivariant message-passing network built on the atomic cluster expansion~\cite{drautz2019,batzner2022}, adapted to two dimensions (MACE-2D), whose outputs are equivariant under $\mathcal{O}(2)$ by construction.
Our final model has about $8\times10^3$ parameters and its learned interactions can be checked against a network-free regression of the same data (Sec.~\ref{sec:pairlaws}).

\subsection{Pairwise interaction kernels.}
To assess independently the effective interactions that the neural networks
infer, we also reconstruct central pairwise interaction kernels directly from
the measured defect trajectories~\cite{lu2019,bongini2017}. In this
description, the velocity of a defect is approximated as a sum of
contributions directed along the lines that join it to its neighboring
defects,
\begin{equation}
\dot{\mathbf{x}}_i=\sum_{j\neq i,\;r_{ij}<r_\mathrm{max}}
F_{s_i\leftarrow s_j}(r_{ij})\,\hat{\mathbf{r}}_{ij},
\label{eq:pair_kernel}
\end{equation}
where $\mathbf r_{ij}=\mathbf{x}_i-\mathbf{x}_j$, $r_{ij}=|\mathbf r_{ij}|$,
$\hat{\mathbf r}_{ij}=\mathbf r_{ij}/r_{ij}$, and $s_i$ is the species of
defect $i$. A positive $F$ thus corresponds to repulsion.

Each kernel depends on the separation and on the species of the two
interacting defects. The first species index identifies the responding
defect, and the second identifies the defect that contributes to its velocity. We write this pair as $s_i\leftarrow s_j$.
We do not impose reciprocity, $F_{s\leftarrow s'}\neq F_{s'\leftarrow s}$ in
general, because the effective velocity contributions may differ between
defect species ~\cite{puitandy2026topology}.

Rather than assume an analytical form for the kernels, we discretize the
separation into equally spaced points $r_k=k\,\Delta r$ and represent each
kernel by its values $w_k^{ss'}$ at these points, with linear interpolation
between them,
\begin{equation}
F_{s\leftarrow s'}(r)=\sum_k w_k^{ss'}\,\phi_k(r),
\label{eq:kernel_basis}
\end{equation}
where $\phi_k$ are triangular (hat) basis functions centered at $r_k$. The
predicted velocities are therefore linear in the unknown coefficients,
\begin{equation}
\dot{\mathbf{x}}_i=\sum_{s'}\sum_k w_k^{s_is'}
\sum_{j:\,s_j=s'}\phi_k(r_{ij})\,\hat{\mathbf{r}}_{ij}.
\end{equation}
We determine all coefficients simultaneously by linear least squares,
\begin{equation}
\{w_k^{ss'}\}=\arg\min\sum_{\text{frames}}\sum_i
\bigl|\dot{\mathbf x}_i-\mathbf v_i\bigr|^2,
\label{eq:kernel_lsq}
\end{equation}
where $\mathbf v_i$ is the measured velocity of defect $i$ and the sum runs
over all defects and frames. This gives an independent, nonparametric
estimate of the effective central pair interactions. We compare it with the
interaction laws that the neural networks give.
The pair-kernel fit is equivalent to stochastic force inference~\cite{frishman2020} with a central pair basis. A many-body basis for this method grows rapidly with the number of species and the number of geometric variables, and most of its bins contain few defect triplets. The GNN gives a compact many-body description, and the same architecture restricted to pair terms gives a direct pairwise control.

\subsection{Re-simulation and evaluation of the learned dynamics.}
\label{sec:resim}

A low training loss does not necessarily mean that a network has learned
the correct defect dynamics. The loss measures how accurately the network
predicts defect velocities one step ahead on configurations taken from
the PDE simulation. During re-simulation, however, the network evolves
the defects using its own predictions, allowing small errors to accumulate
over time. These errors can affect the coarsening rate, species
composition and spatial arrangement of the defects. We therefore test
whether the learned dynamics can reproduce the many-defect evolution of
the PDE simulations.

We use the same procedure for the passive XY model and the contractile
polar fluid. For each system, we train two networks on the same defect
tracks. The first is a full many-body network, in which the presence of a
third defect can modify the interaction between two defects. The second
is a two-body network based on Eq.~\eqref{eq:twobody}, in which the
velocity is expressed as a sum of independent central pair forces. For
the XY model, we omit the concentration and $\zeta$ inputs. The resulting
two-body network describes an effective pair interaction inferred from
the many-defect dynamics, rather than the interaction between an isolated
pair. We use each trained network to evolve defects from the initial defect
configurations of the PDE simulations. For the XY model, these are 30 seeds
that were used neither in training nor in validation. For the active fluid,
they include the held-out seed at each $\zeta$ and all seeds at
$\zeta = 17$, none of which were used in training. We then compare the resulting dynamics with
the corresponding PDE simulations using four measures.

\noindent(i) \emph{Defect density.}
We measure the relative error in the defect density using
\begin{equation}
  {E_\rho}=\operatorname*{median}_{t}\,
  \bigl|\ln[{\rho_\mathrm{sim}(t)/\rho_\mathrm{PDE}(t)}]\bigr|.
  \label{eq:EN}
\end{equation}
Here $\rho_\mathrm{sim}(t)$ is the defect density in the particle
simulation that the trained network drives, and $\rho_\mathrm{PDE}(t)$ is
the defect density in the PDE simulation that starts from the same initial
configuration. The logarithm treats overestimates and underestimates symmetrically,
while the median reduces the influence of early-time transients. For the
XY model, we calculate this error over $10^2\le t\le10^4$.

\noindent(ii) \emph{Coarsening kinetics.}
For a pair force proportional to $1/r$ and constant mobility, the defect
density follows $\dot\rho=-k\rho^2$, where $k$ is constant. In the passive XY
model, the logarithmic dependence of vortex mobility on the mean defect
spacing introduces a correction to this law~\cite{yurke1993}. We
characterize this correction using the slope
$s=\mathrm{d}\ln(-\dot\rho/\rho^2)/\mathrm{d}\ln\rho$ and the prefactor $K$
of the coarsening law derived in Ref.~\cite{yurke1993}. A value of
$s=0$ indicates that the coarsening rate has no logarithmic correction.

\noindent(iii) \emph{Species composition.}
The contractile polar fluid contains three defect species. Since the
total topological charge is zero in the periodic system,
$\rho_\mathrm{sad}\simeq \rho_\mathrm{out}+\rho_\mathrm{in}$. We therefore
characterize the species composition using the fraction of out-asters
among all asters,
$\phi=\rho_\mathrm{out}/(\rho_\mathrm{out}+\rho_\mathrm{in})$.
This measure is not applicable to the XY model, which has only one
defect species for each charge.

\noindent(iv) \emph{Spatial structure.}
We compare the pair correlation functions of like and opposite charges
to determine whether the network reproduces the spatial arrangement of
the defects. We quantify the difference using the root-mean-square error
\begin{equation}
  \mathrm{RMSE}=
  \left[\frac{1}{n}\sum_{k=1}^{n}
  \left(g_\mathrm{PDE}(x_k)-g_\mathrm{sim}(x_k)\right)^2
  \right]^{1/2}.
  \label{eq:Eg}
\end{equation}
We calculate separate errors for opposite and like charges,
$\mathrm{RMSE}_\mathrm{opp}$ and $\mathrm{RMSE}_\mathrm{like}$.

For the active fluid, we evaluate measures (i), (iii) and (iv) separately at each
value of $\zeta$ and report the median across contractilities.

\section{Results}
\subsection{Validation on XY model}

\label{sec:xy}

\begin{figure}[t]
  \centering
  \includegraphics[width=\columnwidth]{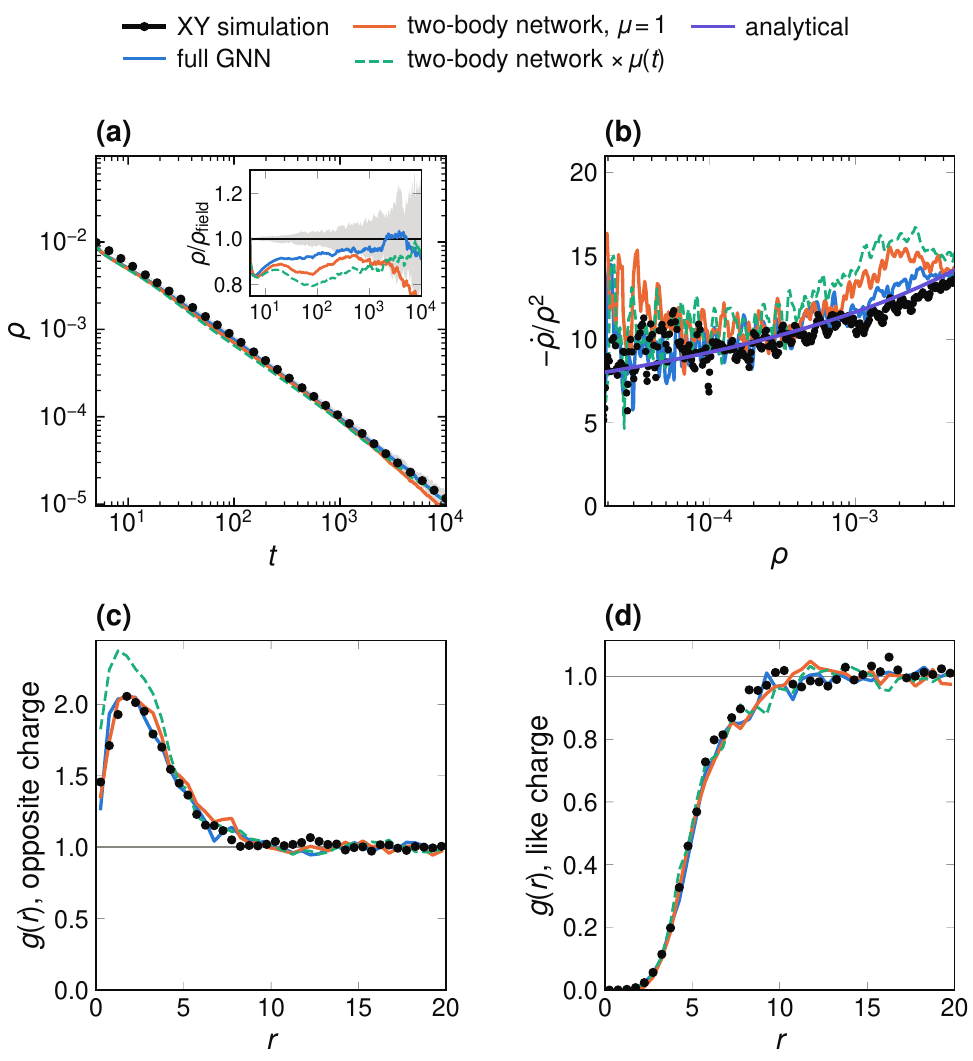}
  \caption{\textbf{XY model control:} Effective pair law in the XY model.
Black: PDE simulations. Blue: full (many-body) network.
Orange: two-body network ($\mu=1$). Green, dashed: two-body network multiplied
by a learned mobility $\mu(t)$. Violet: passive law, Eq.~\eqref{eq:yurke}, 
(a)~Defect density $\rho=N/L^2$ ($L=1024$, lattice units) against time $t$;
inset, $\rho_\mathrm{sim}/\rho_\mathrm{PDE}$, the density of each network simulation divided by the PDE density; gray band, 16--84\% of the PDE seeds.
(b)~{$-\dot\rho/\rho^2$ against $\rho$}; a horizontal line means no logarithmic correction.
(c),~(d)~Pair correlation $g(r)$ of opposite and like charges. Lengths in lattice units. Controls are in
Appendix~\ref{app:xy}.}
  \label{fig:xy_contrast}
\end{figure}

We use the results reported by Yurke \textit{et al.}~\cite{yurke1993} as a control for our system. In this model, topological defects of charge $\pm1$ interact through the two-dimensional Coulomb potential. Their coarsening is described by pair interactions together with a mobility that depends logarithmically on the defect spacing~\cite{yurke1993,bray1994}. We train the networks of Sec.~\ref{sec:methods} on defect trajectories from XY simulations on a $1024^2$ lattice, and we evaluate them on 30 seeds that were not used in training, as described in Sec.~\ref{sec:resim}. Figures~\ref{fig:xy_contrast}(a)--(d) show that the effective two-body law performs nearly
as well as the full many-body network across all three metrics that apply to the XY model. Both models reproduce
the defect density observed in the PDE simulations, with errors of about
$13\%$ for the pair law and $7\%$ for the full network. In addition, the pair law also captures the coarsening kinetics, including
the logarithmic correction seen in the XY model. Its fitted logarithmic
exponent ($s=0.086$) is very close to the PDE simulations value ($s=0.089$). The pair law also reproduces
the spatial correlations between both like and opposite defects, with
accuracy comparable to the full network. Together, these results show that in the passive XY model, an effective two-body law is sufficient to capture not only the defect density and coarsening
dynamics, but also the spatial organization of defects. In this case, a
pairwise description performs nearly as well as the full many-body network. This effective pair law should be distinguished from the interaction between two isolated defects, where no other defects are present to influence the force. When we use the full network to calculate the forces between isolated pairs and sum these forces in the particle simulation, we obtain $s=0.054$, which captures only part of the logarithmic correction (Appendix~\ref{app:xy}). In contrast, the two-body network is trained on coarsening configurations containing many interacting defects. Its learned pair law therefore also incorporates the average influence of the surrounding defects. 

Appendix~\ref{app:xy} contains the corresponding controls: the
isolated-pair interaction recovered by the network, the reproduction of
Yurke coarsening by the full network, the same comparison in a $256^2$
system with directly fitted central pair kernels, and pair laws with a
learned mobility.

\subsection{Polar active fluid}
\label{sec:active}
We now use the GNN on the data obtained from  the PDE simulations of the model contractile polar fluid of
Eqs.~\eqref{eq:polarization} and \eqref{eq:concentration}. 
Both networks of Sec.~\ref{sec:resim} are trained on 9 of the 10 seeds at
each of 12 values of the contractility between $\zeta = 10$ and $50$, using
defect tracks up to $t = 2000$. At each $\zeta$, the remaining seed is held
out from training. All seeds at $\zeta = 17$ are also held out, so that this
activity is never seen during training. We re-simulate the defect dynamics from the initial conditions of the PDE simulations and evaluate the networks as described in Sec.~\ref{sec:resim}.

\begin{figure}[t]
  \centering
  \includegraphics[width=\columnwidth]{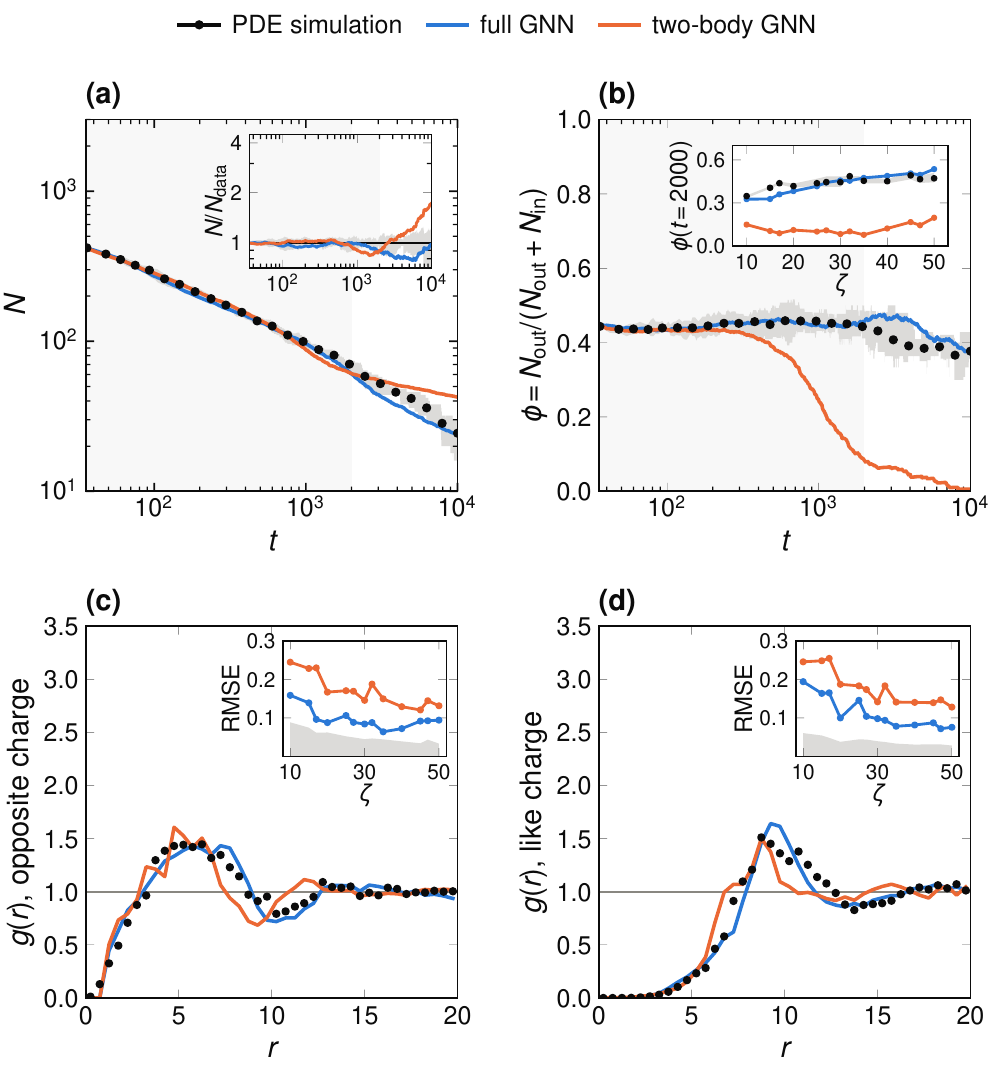}
  \caption{\textbf{GNN on a contractile polar fluid:} Coarsening of the contractile polar fluid at $\zeta=30$. Black: PDE simulation; blue: full GNN;
  orange: two-body GNN. Both networks are trained on $t\le2000$ (light shading in (a) and (b)). Gray band: variability between PDE seeds. (a)~Defect density
  $\rho(t)=N/L^2$ ($L=100$); inset, $\rho_\mathrm{sim}/\rho_\mathrm{PDE}$, the density of each GNN simulation divided by the PDE density. (b)~Out-aster share of the asters, $\phi$, against $t$; inset, $\phi$ at $t=2000$ against $\zeta$. (c),~(d)~Pair correlation $g(r)$ of opposite and
  like charges; inset, RMSE against $\zeta$, with the noise floor of the PDE $g(r)$ (gray).}
  \label{fig:active_contrast}
\end{figure}

Figure~\ref{fig:active_contrast}(a) shows that the two-body network does not reproduce the annihilation dynamics at late times. At $t=10^4$, its defect density exceeds the PDE value by $74\%$, while the error of the full network is only $1\%$. The difference becomes clearer when we look at the defect composition (Fig.~\ref{fig:active_contrast}(b)). In the PDE simulations, the out-aster share $\phi$ stays nearly constant in time at each $\zeta$. The full network reproduces this behavior. The pair law, in contrast, gives a different composition, with fewer out-asters and more in-asters and saddles than the PDE simulations. At $t=2000$ (median over $\zeta$ of the ratio to the PDE), the pair law keeps only $19\%$ of the out-asters, but it has $20\%$ more in-asters and $9\%$ more saddles. These densities are not charge-neutral: in the pair-law re-simulations, $\rho_\mathrm{sad}$ is larger than $\rho_\mathrm{out}+\rho_\mathrm{in}$ by a median of $32\%$ of $\rho_\mathrm{sad}$. The cause is that the pair law pulls in-asters onto each other. The re-simulation merges two asters of the same species when they are closer than $0.5$, and each merge removes one $+1$ charge without a saddle (Appendix~\ref{app:crowd}). The PDE has no merges, and the full network has almost none. The errors in the species densities partly cancel, so at $t=2000$ the total defect density of the pair law is within $-13\%$ to $+15\%$ of the PDE value at all $\zeta$. After the training range the total density also fails. The pair law also fails to reproduce the spatial defect configurations (Figs.~\ref{fig:active_contrast}(c) and \ref{fig:active_contrast}(d)). Thus a match of the total defect density alone does not capture the underlying defect dynamics. The insets of
Figs.~\ref{fig:active_contrast}(c) and \ref{fig:active_contrast}(d) show the
RMSE at each value of $\zeta$. The gray band shows the noise level of the PDE $g(r)$. For the two-body GNN, $82\%$ of the squared error comes from $3\le r<12$. Over all contractilities, the median RMSE of the pair law is $0.17$ for opposite charges and $0.17$ for like charges. The full network gives $0.092$
and $0.098$. These failures are not caused by a random poor fit of the pair law. We trained three independent copies of each network, and further copies with other sizes and architectures (14 two-body and 14 many-body copies in total; see Appendix~\ref{app:species}). Every pair-law copy is worse than every many-body copy on the out-aster count and on both pair-correlation errors. 

To understand why the pair law fails, we performed two tests
(Appendix~\ref{app:crowd}). First, we measured how neighboring defects
affect the approach of an out-aster towards its nearest saddle. When
two or more defects are within $r=3$, the approach speed at $r=1$--$2$
drops to $0.43$ of its isolated value ($\zeta=25$--$50$). The full
network \textsf{c} and a smaller many-body network \textsf{c-small}
(Appendix~\ref{app:species}) capture this slowdown ($0.49$ and $0.53$), whereas
the pair law predicts almost no change ($0.98$). Second, we compared annihilation statistics with the PDE. Although
$95$--$98\%$ of annihilating pairs are mutual nearest neighbors of
opposite charge, the pair law predicts an out-aster loss rate
$1.8$ times higher than the PDE rate and an in-aster loss rate only
$0.75$ times as high (networks trained on $t\le2000$; Appendix~\ref{app:crowd}). Thus, the pair law identifies the correct
annihilation partners but misses the crowd-induced slowdown of
out-asters. This leads to an incorrect species composition, although up to
$t=2000$ the total defect density $\rho(t)$ stays close to the PDE value. Unlike in the passive
XY model, an effective pair law is therefore insufficient to describe
coarsening in the active fluid. The calculation of the $g(r)$ for different configurations 
is discussed in Appendix~\ref{app:species}.

\subsection{Effective pair interactions and contractility}
\label{sec:pairlaws}
At a fixed defect density, the coarsening slows down as contractility increases
(Appendix~\ref{app:chain}). A common explanation for this behavior
is that contractility weakens the attraction between asters and saddles. Our previous work ~\cite{mondal2025} proposed that contractility screens
this attraction. Although screening is a collective effect, it does not rule out a pairwise description. For example, in an electrolyte, collective effects lead to the effective pairwise
Debye--H\"uckel potential \cite{hansen2013}, while in the XY model, many-body effects
enter only through a mean-field mobility (Sec.~\ref{sec:xy}). This
raises the question of whether the effect of contractility can
similarly be captured by an effective pair law that depends on
$\zeta$ and the local concentration.

\begin{figure}[t]
  \centering
  \includegraphics[width=\columnwidth]{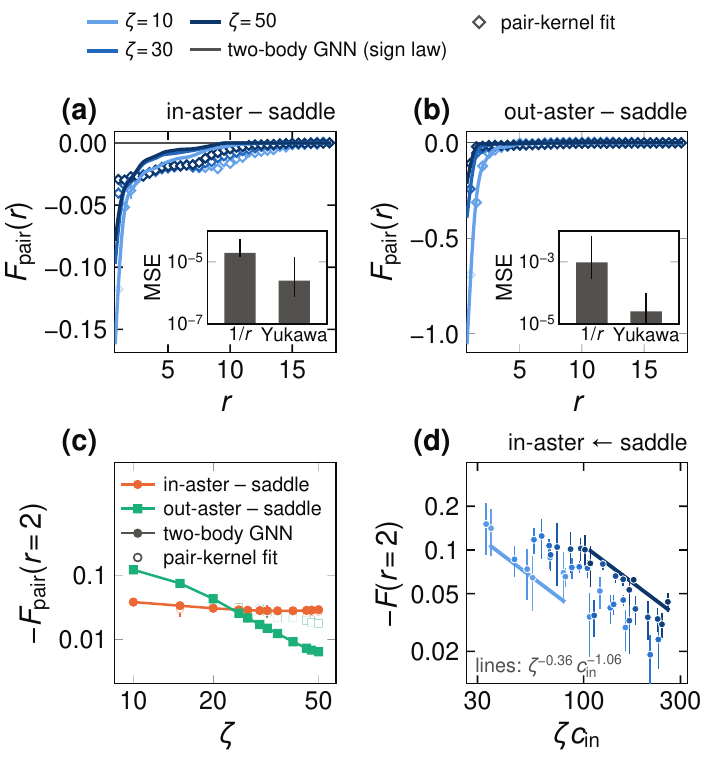}
  \caption{\textbf{Two-body effective force laws.} (a),(b)~Effective aster--saddle interaction laws as a function of defect separation and their dependence on contractility. Lines indicate the learned interaction from the two-body GNN (Appendix~\ref{app:network}). Diamonds indicate the pair-kernel fit of the measured velocities. Insets: mean squared error of least-squares fits of $1/r$ and of the
  screened force $\kappa K_1(\kappa r)$ to the network laws;
  bars, median over $\zeta$; 
  (c) Aster--saddle attraction $-F_\mathrm{pair}(r{=}2)$. Filled symbols and lines: two-body GNN with the charge-sign constraint (opposite charges attract and like charges repel; Appendix~\ref{app:network}). Open symbols: pair-kernel fit.
  (d) Force of the saddle on the in-aster, $-F_{\mathrm{in}\leftarrow\mathrm{sad}}(r{=}2)$, as a function of $\zeta c_\mathrm{in}$ for all $c_\mathrm{in}$ bins. Symbols show the pair-kernel fit for the held-out seed, and lines show the joint fit.}
  \label{fig:pairlaws}
\end{figure}

We therefore describe the effect of contractility through the effective pair
laws of the two-body GNN [Eq.~\eqref{eq:twobody}]. We test the learned laws against the \emph{pair-kernel fit} (Sec.~\ref{sec:methods}), which fits free central kernels [Eq.~\eqref{eq:pair_kernel}] to the measured velocities for each species pair,
in-aster concentration bin and $\zeta$.
Figures~\ref{fig:pairlaws}(a) and (b) show the learned  effective two-body forces as a function of the separation between the defects. Both pairs are attractive and weaken as $\zeta$
increases. We compare the learned two-body effective forces to the passive Coulomb law and to a screened Yukawa force law. The least-squares fits to the network laws show that the 2D screened force $F=-A\kappa K_1(\kappa r)$, which
reduces to $-A/r$ for $\kappa\to0$, lowers the mean squared error of $1/r$ by
factors of $8$ (in-aster) and $39$ (out-aster) (insets of
Figs.~\ref{fig:pairlaws}(a) and (b)), suggesting that the interactions may be different from the passive Coulomb laws. Figure~\ref{fig:pairlaws}(c) shows the attraction at $r=2$, the only distance at which all four aster--saddle channels are reliable, for in-asters in the concentration bin $c_\mathrm{in}=4.25$--$6.5$ used in panels (a) and (b).
At this fixed concentration, the out-aster attraction decreases steeply with $\zeta$. In the network it falls as $\zeta^{-1.97}$,  and in the pair-kernel fit it falls as $\zeta^{-1.14}$.
The in-aster attraction, in contrast, changes little with $\zeta$. It falls as $\zeta^{-0.17}$ in the network and as $\zeta^{-0.23}$ in the pair-kernel fit. At fixed concentration, contractility therefore weakens mainly the out-aster attraction. Figure~\ref{fig:pairlaws}(d) further separates the effects of
contractility and concentration on the in-aster attraction.
In-asters at higher concentrations attract saddles more weakly.
A joint fit gives
$-F(r{=}2)\propto\zeta^{-0.36}c_\mathrm{in}^{-1.06}$,
showing that the attraction depends much more strongly on concentration
than on activity. The fitted activity and concentration exponents are $-0.36$ and $-1.06$, respectively. Accounting for the uncertainty in the fits, the activity exponent ranges from $-0.53$ to $-0.24$, while the concentration exponent ranges from $-1.22$ to $-0.92$. At fixed $c_\mathrm{in}$, the joint fit predicts that increasing $\zeta$ from $10$ to $50$ reduces the force on the in-aster by a factor of $1.8$, with a range of $1.5$ to $2.4$ when the uncertainty in the fit is taken into account. This factor is larger than the factor of $1.3$--$1.4$ in Fig.~\ref{fig:pairlaws}(c) because panel (d) shows only the force on the in-aster, whereas panel (c) shows the mean of the forces on the in-aster and on the saddle. When all frames are included and $c_\mathrm{in}$ is not held fixed, the in-aster attraction decreases approximately as $\zeta^{-0.8}$. This marginal exponent is steeper because the mean $c_\mathrm{in}$ of the in-asters also increases with $\zeta$. Much of the observed weakening therefore comes from the increase in concentration rather than from activity alone. At the same value of $\zeta c_\mathrm{in}$,
increasing concentration weakens the attraction more than increasing
contractility. The full network shows the same overall trends. This weakening is also reflected in the dynamics on real configurations.
When the activity input to the full network is increased from
$\zeta=20$ to $50$, the approach speed towards the nearest opposite
charge decreases for all three defect types. The pair law shows a
similar trend, although it predicts a stronger reduction for out-asters.
Despite capturing the weakening of pair interactions, the pair law
still removes out-asters too quickly (Sec.~\ref{sec:active}).
This suggests that pair interactions largely determine the overall
coarsening rate, while reproducing the defect composition also requires
the effects of surrounding defects on out-asters, which cannot be
captured by a pairwise description alone.

\subsection{A hypothesis for the weakening of the in-aster attraction}
\label{sec:mechanism}

Section~\ref{sec:pairlaws} and Appendix~\ref{app:chain} show three effects of
contractility. First, the aster--saddle attraction becomes weaker with
increasing $\zeta$, and at fixed $c_\mathrm{in}$ this weakening occurs mainly
in the out-aster channel [Fig.~\ref{fig:pairlaws}(c)]. Second, the in-aster
attraction becomes weaker with increasing local concentration
$c_\mathrm{in}$ [Fig.~\ref{fig:pairlaws}(d)]. Third, at a fixed defect
density, the coarsening is slower at large $\zeta$
(Fig.~\ref{fig:chain}, Appendix~\ref{app:chain}).

\begin{figure*}[t]
  \centering
  \includegraphics[width=\textwidth]{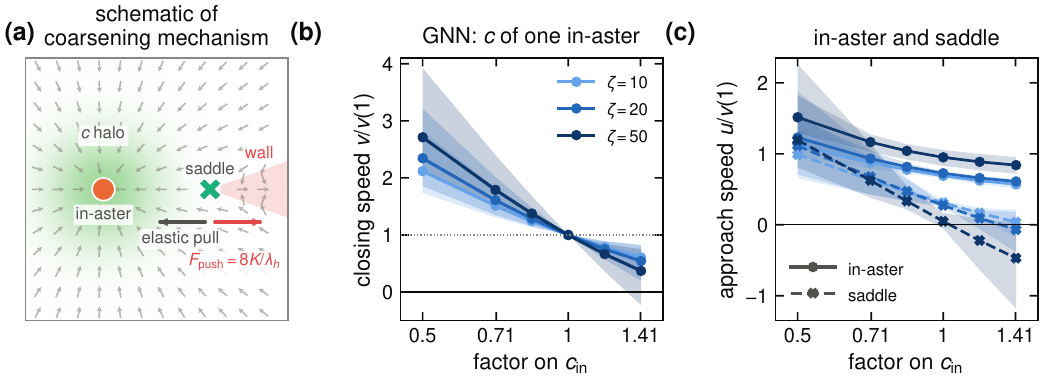}
  \caption{\textbf{A possible mechanism for the concentration dependence of
the in-aster attraction}.
(a)~Schematic: the concentration halo (green shading) of an
in-aster and the polarization $\mathbf p$ (arrows) near a saddle at high
$\zeta c$.  The winding
of the saddle therefore collects in a wall (red wedge) that points away
from the aster. The wall pushes the saddle away with the force
$F_\mathrm{push}$, Eq.~\eqref{eq:push} (red arrow). This push
opposes the elastic pull toward the aster (gray arrow).
(b)~Network test of the halo effect in the many-body system.  The closing speed $v(s)$ of the in-aster and its saddle, divided by its value $v(1)$ without a change in concentration ($c_\mathrm{in}\to s\,c_\mathrm{in}$), at the $\zeta$ inputs
10, 20 and 50 (blues). Lines: mean
of six copies of the full network (three of \textsf{c} and three of \textsf{c-small}); bands: range of the copies.
(c)~The same test, split into the approach speed $u$ of the in-aster
(circles, solid lines) and of the saddle (crosses, dashed lines). The change of
$c_\mathrm{in}$ acts mainly on the saddle.}

  \label{fig:mechanism}
\end{figure*}

The networks show these effects, but they do not show their physical origin.
Here we propose a hypothesis for the in-aster channel that addresses its
dependence on $c_\mathrm{in}$, the second effect above. The hypothesis does not
explain the strong $\zeta$ dependence of the out-aster channel. The concentration halo
of an in-aster pushes a nearby saddle away, and this push partly cancels the
elastic attraction. We do not derive this mechanism from the many-body
dynamics. Instead, we motivate it with a calculation for an isolated pair,
and we then test one of its predictions (Fig.~\ref{fig:mechanism}). We
proceed in three steps. First, we calculate the force of the halo of an
isolated in-aster on a nearby saddle. Second, we discuss why this result
cannot apply directly to the many-body system. Third, we test a qualitative
prediction of the calculation with the trained networks and with pinned
defects in the PDE. These tests can give evidence in support of the hypothesis, but they are not a proof of the hypothesis.

\textit{1. Concentration field pushes on a nearby saddle.} Outside the core of a static
in-aster, $\mathbf p=\mathbf p_\mathrm a\equiv-\hat{\mathbf r}$, where $r$ is
the distance from the core, and the flux in Eq.~\eqref{eq:concentration} is
zero. This gives the halo
\begin{equation}
  c(r)=c_0\,e^{-r/\ell_c},\qquad \ell_c=D/v_0=2.5 .
  \label{eq:halo}
\end{equation}
The in-aster halos in the data follow Eq.~\eqref{eq:halo} within $2$--$6\%$. Inside
the halo, the contractile term $\zeta\nabla c$ of Eq.~\eqref{eq:polarization}
acts on $\mathbf p$ as an external field of strength $h=\zeta v_0c/D$ along
the aster pattern (Appendix~\ref{app:halo}). It resists any rotation of
$\mathbf p$ away from the aster pattern. It keeps $\mathbf p$ along the aster
pattern over the length
\begin{equation}
  \lambda_h=\sqrt{K/h}=\sqrt{KD/(\zeta v_0c)} ,
  \label{eq:lambda_h}
\end{equation}
which decreases with increasing $\zeta c$.

For a saddle at distance $d$ from the in-aster, the deviation of $\mathbf p$
from the aster pattern must rotate by $2\pi$ around each loop. For
$\lambda_h(d)\ll d$, the rotation accumulates in a narrow wall that points
directly away from the aster [Fig.~\ref{fig:mechanism}(a)]. The wall's tension
decreases away from the aster. The halo pushes the saddle away with the force
(Appendix~\ref{app:halo})
\begin{equation}
  F_\mathrm{push}=\frac{8K}{\lambda_h(d)}
  =8\sqrt{\frac{K\zeta v_0\,c(d)}{D}} ,
  \label{eq:push}
\end{equation}
which is equal to the wall's tension at the saddle. This push counteracts the
elastic pull, which in the passive limit is the Coulomb force $2\pi K/d$. The
resulting net attraction is approximately
\begin{equation}
  F(d)\approx\frac{2\pi K}{d}-\frac{8K}{\lambda_h(d)} ,
  \label{eq:net_force}
\end{equation}
for $\lambda_h\ll d$ and $\lambda_h\ll\ell_c$.

The calculation yields two predictions:
\begin{itemize}
\item[(i)] The push increases with $(\zeta c)^{1/2}$. It becomes larger than the pull for $\lambda_h(d)<(4/\pi)\,d$.
\item[(ii)] At fixed $\zeta$, a larger $c_\mathrm{in}$ slows down the approach of in-aster and saddle. The push acts on the saddle. So the change mainly shows up in the motion of the saddle.
\end{itemize}

\textit{2. From one pair to the many-body system.} The above calculation is for a
single pair in a clean box. In the many-body system, things are more
complicated for three reasons. First, the concentration is not zero outside the
in-aster. So the halo is on top of a background, which also acts on $\mathbf p$.
Second, other defects are nearby for every pair. Their own deformations of
$\mathbf p$ overlap with the aster pattern. So near the saddle, $\mathbf p$ is
not only governed by the aster. Third, the halo only partly keeps $\mathbf p$.
Between the in-aster and a nearby saddle, $\mathbf p$ still deviates strongly
from the aster pattern. So the wall does not fully form. For typical values of
$c_\mathrm{in}$, Eq.~\eqref{eq:net_force} predicts a push much larger than the
pull. So the saddle would be repelled. But in the data, the net
in-aster-saddle force is still attractive (Sec.~\ref{sec:pairlaws}). Thus the
push in the coarsening system is much weaker than for the isolated pair. The
wall itself cannot be seen in the networks. But we can test a consequence of it
in the many-body system.

\textit{3. Test in the many-body system.} The previous tests identify a concentration-dependent push that weakens the attraction between an in-aster and a saddle. However, these tests do not establish whether the same mechanism remains important in a many-body system, where each defect interacts with its surrounding defects. We therefore test whether changing the concentration associated with a single in-aster affects the motion of a nearby saddle, while keeping the rest of the many-body environment unchanged.

The networks receive the concentration $c$ only as a single value, $c_\mathrm{in}$, assigned to each in-aster. They have no information about the halo structure or the concentration gradient $\nabla c$. Nevertheless, we can test prediction (ii), which follows from the proposed push mechanism, by modifying $c_\mathrm{in}$ for one in-aster while keeping all other inputs unchanged. We use the first frame with $\rho\le0.03$ from each run at $\zeta=20$, $30$ and $50$. In each frame, we identify all in-aster--saddle pairs with $1\le r\le4$ for which the two defects are each other's nearest opposite charges. This gives a total of 517 pairs.

For each pair, we multiply the in-aster concentration $c_\mathrm{in}$ by a factor $s$ and evaluate the network again on the same frames, with its $\zeta$ input set to $10$, $20$ and $50$. Thus the $\zeta$ input of the network is not the $\zeta$ of the run from which the frame comes. We consider six values of $s$, namely $0.5$, $0.71$, $0.84$, $1$, $1.19$ and $1.41$. We project the predicted velocities onto the line joining the two defects. We denote by $u_\mathrm{in}$ the speed of the in-aster towards the saddle and by $u_\mathrm{sad}$ the speed of the saddle towards the in-aster. Their sum, $v=u_\mathrm{in}+u_\mathrm{sad}$, gives the closing speed of the pair. All velocities are normalized by the closing speed $v(1)$ obtained without modifying the concentration.
Increasing $c_\mathrm{in}$ consistently slows the approach of the pair at all three activity values [Fig.~\ref{fig:mechanism}(b)]. This agrees with prediction (ii). In addition, the effect of changing $c_\mathrm{in}$ becomes stronger with increasing $\zeta$, as expected if the push contributes a larger fraction of the net force at higher activity.
Figure~\ref{fig:mechanism}(c) further separates the closing speed into the contributions from the in-aster and the saddle. The saddle responds much more strongly to changes in concentration than the in-aster. At $s=1.41$, the saddle speed decreases to $0.04$, $-0.07$ and $-0.47$ times the original closing speed, whereas the in-aster speed remains between $0.57$ and $0.84$. Thus, at $\zeta\ge20$, the saddle moves away from the in-aster on average, even as the in-aster continues to approach it. This indicates that the concentration associated with an in-aster primarily affects the motion of its partner, rather than acting simply as a drag on the in-aster itself.
Appendix~\ref{app:pinned} provides an independent test of this mechanism in the PDE using pinned defects and frozen concentration fields. There, increasing the halo concentration also weakens the static attraction on the saddle, which accounts for nearly the entire change in the pair interaction.
\section{Discussion}
\label{sec:discussion}
We have used two-body and many-body graph neural networks, trained on the
same defect trajectories, to test whether the coarsening of a contractile
polar fluid can be described by pair interactions. In the passive XY model,
an effective pair law reproduces the defect density, the logarithmic
correction to coarsening and the pair correlations. In the active fluid, it fails to predict the defect density at long time scales, the defect configurations and the interactions.
The many-body network reproduces all three. The failure of the pair law is
not a matter of capacity: it persists for every network size we trained and
for free central kernels fitted directly to the measured velocities. Its
main source is a slowing of the approach between out-asters and saddles in
crowded neighborhoods, which a sum of pair terms cannot represent. Matching
the coarsening rate is therefore not sufficient to validate a defect model;
the species composition and the spatial correlations are more stringent
tests.

The effective attraction between asters and saddles is short-ranged, is
better described by a screened force than by the Coulomb law, and weakens
with increasing contractility. At a fixed in-aster concentration, this
weakening occurs mainly in the out-aster attraction, whereas the in-aster
attraction depends mainly on the local concentration. This supports the screening conjectured in
Ref.~\cite{mondal2025}. At a fixed defect density, the slower coarsening
at higher contractility comes mainly from this change in the effective
interactions, not from the configuration.
Consistent with this picture,
increasing the concentration of one in-aster in the trained network slows
the approach of the pair, mainly through the motion of the saddle, and more
strongly at higher contractility. The push estimated for an isolated pair is,
however, much larger than the net force in the coarsening system, so this
calculation explains the sign and the trend of the effect but not its size.

Several limitations apply. Because the dynamics is overdamped, trajectories
determine only the product of mobility and force. In the
crowded system, trajectories cannot split the effective interaction $\mu F$
into these two parts. The networks
receive the concentration only as a single number on each in-aster, not the
full halo. The training data cover
early and intermediate times in a single model without hydrodynamic flow.

Defect-level models of active matter usually combine one-body active terms
with pairwise passive interactions~\cite{giomi2013defect,shankar2018defect}.
Our results show that such models can reproduce the coarsening rate while
missing which defects survive and how they are arranged. This is likely
whenever defects carry slow fields, such as density halos, flows or
walls~\cite{mishra2006,angheluta2021,chardac2021}, that extend to their
neighbors, in line with the collective and non-central interactions derived
for active nematics~\cite{vafa2020}. The approach used here requires only
tracked defect positions and species. It can therefore be applied to
defects tracked in experiments, such as actomyosin asters in the cell
cortex~\cite{gowrishankar2012,koster2016} or full-integer defects in
tissues~\cite{guillamat2022}, where the underlying field equations are not
known.

\section*{Author contributions}
SZK performed the simulations. SZK, SM and SS designed research, analyzed data and wrote text. All authors revised the manuscript.

\section*{Conflicts of interest} The authors declare no conflicts of interest.

\section*{Data Availability}

The code used in this work is publicly available on
\href{https://github.com/SamuelZKh/Learning-Emergent-Many-Body-Defect-Interactions-through-Equivariant-Graph-Neural-Networks}{GitHub}.
The code used to generate the active polar fluid data is available
\href{https://github.com/soumyadeep-mondal/2024_Soft_Matter_Coarsening_dynamics_of_aster_defects_in_model_polar_active_matter.git}{here}.
Due to their large size, the analyzed datasets are not hosted in a public data repository. However, they can be regenerated using the codes provided in the repositories above.

\begin{acknowledgments}
The authors thank Ananyo Maitra for fruitful discussions and a critique of the manuscript. SZK acknowledges the MOE fellowship for financial support.~S.M. acknowledges financial support from PMRF (ID: 0203001). S.S. would like to thank Axis Bank Centre for Mathematics and Computing, SERB-DST (No. SERB-22-0223), MOE-STARS (No. 2023-0850), ANRF (No. ANRF/ARG/2025/003123/PS), and IISc for financial support. The authors acknowledge the use of Claude Opus 5.5 to assist with code development and to improve the readability, spelling, and grammar of this manuscript. The authors reviewed and edited the content as needed and take full responsibility for the content of the publication.
\end{acknowledgments}

\bibliography{bib}

\appendix
\section{Defect detection, classification and tracking}
\label{app:tracking}

Defects are detected in each stored frame by calculating the winding number of the polarization angle $\varphi=\arctan(p_y/p_x)$ on the $\Delta x=0.1$ grid. For each grid cell with corners $(i,j)$, $(i+1,j)$, $(i+1,j+1)$ and $(i,j+1)$, the four angular increments $a_1,\dots,a_4$ along its edges are wrapped into $[-\pi,\pi)$ and summed to obtain $\Delta\varphi=\sum_n a_n$. A defect is identified when $|\Delta\varphi|>\pi$, with charge $q=\mathrm{round}(\Delta\varphi/2\pi)=\pm1$. Its position is refined within the grid cell using the corner weights
\begin{equation}
\begin{aligned}
w_0 &= |a_1| + |a_4|, \qquad & w_1 &= |a_1| + |a_2|, \\
w_2 &= |a_2| + |a_3|, \qquad & w_3 &= |a_3| + |a_4|,
\end{aligned}
\end{equation}
and
\begin{equation}
\begin{aligned}
x &= \frac{x_0(w_0+w_3) + x_1(w_1+w_2)}{\sum_n w_n}, \\[6pt]
y &= \frac{y_0(w_0+w_1) + y_1(w_2+w_3)}{\sum_n w_n}.
\end{aligned}
\end{equation}
where $(x_0,y_0)=(i,j)$ and $(x_1,y_1)=(i+1,j+1)$. The grid cell center is used if all weights vanish.

Defects with $q=-1$ are classified as saddles, while $q=+1$ defects are classified as out-asters or in-asters according to whether $\nabla\!\cdot\!\mathbf p$ is positive or negative, respectively. The divergence is evaluated using periodic central differences at the nearest grid point. 
Defects detected in consecutive frames are linked by solving a linear assignment problem~\cite{jaqaman2008}. The linking cost is the minimum-image distance, with a prohibitive penalty for linking defects of opposite charge. As a buffer, tracks may remain undetected for up to three frames. Since linking uses only the charge, the species assigned at the first detection is retained throughout; detections with a different species classification are discarded.
Defect positions are unwrapped and smoothed using a symmetric window of up to five frames, reduced near track ends. The target displacement is the forward difference
\begin{equation}
\mathbf y_i(t_k)=\tilde{\mathbf x}_i(t_{k+1})-
\tilde{\mathbf x}_i(t_k).
\end{equation}
The reliability of the data decreases at short separations because defect positions become uncertain when cores overlap near annihilation. Consequently, the networks receive no training data from the final approach ($r\lesssim1$). Below $r\approx1.25$, depending on $\zeta$, fewer than $0.05$ aster--saddle pairs are available per frame. We refer to this poorly sampled region as the ``data desert'' and indicate it with reduced opacity in the pair-law figures.

\section{Network architecture and training}
\label{app:network}
\begin{figure*}[t]
  \centering
  \includegraphics[width=\textwidth]{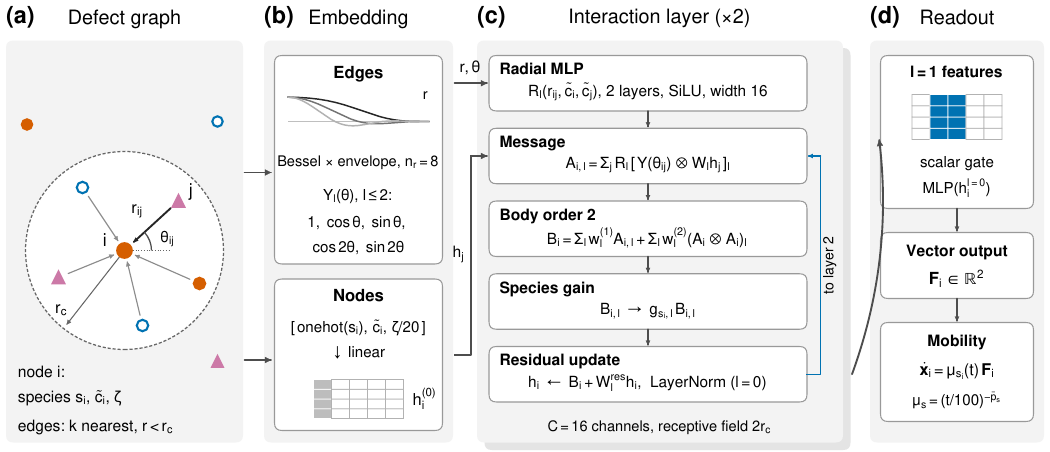}
  \caption{Architecture of MACE-2D.
  (a)~Each frame is a graph. The defects are the nodes, and each node carries
  its species $s_i$, its local concentration $\tilde c_i$ and the activity
  $\zeta$. A directed edge $j\to i$ connects defect $i$ to each of its $k$
  nearest neighbors with $r_{ij}<r_c$ (dashed circle). An edge carries only
  the distance $r_{ij}$ and the angle $\theta_{ij}$.
  (b)~Embedding. The distance is expanded in $n_r=8$ Bessel functions
  multiplied by a smooth envelope, and the angle in circular harmonics
  $Y_l(\theta)$ with $l\le2$. A linear layer maps the node inputs to the
  initial features $h_i^{(0)}$. Each feature array has $C=16$ channels with
  one slot for each harmonic (gray: $l=0$, blue: $l=1$, green: $l=2$).
  Only the $l=0$ slots of $h_i^{(0)}$ are non-zero.
  (c)~Interaction layer, applied two times. A radial network $R_l$ weights
  each edge. The messages $A_{i,l}$ sum the neighbor features coupled to
  $Y(\theta_{ij})$ by the Clebsch--Gordan product $\otimes$. The update
  $B_i$ combines a linear term and a quadratic term $A_i\otimes A_i$; the
  quadratic term gives three-body contributions. A species-dependent gain and
  a residual update follow. The output of layer~1 is the input of layer~2,
  so defect $i$ receives information from distances up to $2r_c$.
  (d)~Readout. A gate computed from the $l=0$ features scales the $l=1$
  features, which give the vector $\mathbf F_i$. The velocity is
  $\dot{\mathbf x}_i=\mu_{s_i}(t)\mathbf F_i$ with the fixed mobility
  $\mu_s(t)=(t/100)^{-\bar p_s}$. All operations are equivariant under
  rotations and reflections, and $\mathbf F_i$ is not the gradient of an
  energy. The many-body model \textsf{c} uses $r_c=10$ and $k=48$ (8064
  parameters). The two-body models use one interaction layer with
  correlation order 1, $r_c=20$ and $k=128$, and their
  readout gate depends only on $h_i^{(0)}$; thus $\mathbf F_i$ is a sum of
  pair forces.}
  \label{fig:si_mace2d}
\end{figure*}
 
\subsection{MACE-2D}
Each frame is represented as a graph with defects as nodes. Directed edges connect each defect to its $k=48$ nearest neighbors within a cutoff $r_c=10$ (100 grid spacings). The two-body network uses $r_c=20$ and $k=128$. An edge envelope increases smoothly from zero at $r=0.25$ to unity at $r=0.5$. These choices were guided by validation tests. Increasing the many-body cutoff to $r_c=12$ or $16$ worsened the defect-density error in full simulations ($0.129$--$0.143$, compared with $0.098$--$0.120$ for $r_c=10$). We therefore retained $r_c=10$.

Rotational information is represented using circular harmonics up to $l_{\max}=2$,
\[
Y(\theta)=(1,\cos\theta,\sin\theta,\cos2\theta,\sin2\theta).
\]
Radial information is expanded in Bessel functions multiplied by smooth quintic envelopes. In each interaction layer, messages are constructed as
\begin{equation}
A_{i,l}=\sum_j R_l(r_{ij},\tilde c_i,\tilde c_j)
\bigl[Y(\theta_{ij})\otimes W_l h_j\bigr]_l,
\end{equation}
where $R_l$ is a two-layer SiLU radial network and $\otimes$ denotes the 2D Clebsch--Gordan product, truncated at $l\le2$. The many-body representation includes both linear and quadratic message correlations,
\[
B_i=\sum_l w_l^{(1)}A_{i,l}
+\sum_l w_l^{(2)}(A_i\otimes A_i)_l.
\]
This is followed by a species-dependent gain and a residual update.
The main many-body model, denoted by \textsf{c}, is designed to predict defect motion by accounting for both pairwise interactions and the influence of the surrounding defects. Its architecture consists of two successive interaction layers, each of which aggregates information from neighboring defects. The model uses $C=16$ feature channels to represent each defect, $n_r=8$ radial basis functions to encode inter-defect distances, and a radial network with width 16. Since information is updated twice, a defect can receive information indirectly from defects up to a distance $2r_c$ away. Thus, unlike a purely pairwise model, \textsf{c} can learn how the local defect environment modifies the motion of a given defect.

The network predicts a vector $\mathbf F_i$ from the final $l=1$ features, which transform as vectors under rotations and reflections. A scalar-dependent gate controls the contribution of these vector features, ensuring that the predicted motion respects the symmetries of the system. The resulting velocity is written as
\begin{equation}
\dot{\mathbf x}_i=\mu_{s_i}(t)\mathbf F_i,
\qquad
\mu_s(t)=(t/100)^{-\bar p_s}.
\end{equation}
Here, $\mathbf F_i$ is the learned interaction contribution, while $\mu_s(t)$ is a prescribed, species-dependent mobility that accounts for the time dependence of defect motion. The exponents $\bar p_s=(0.183,0.072,0.265)$ for out-asters, in-asters and saddles, respectively, are fixed to the averages obtained from two earlier fits in which they were learned jointly with the network.

\subsection{Charge-sign constraint}
\label{app:sign}
The pair laws of Fig.~\ref{fig:pairlaws} come from a two-body network with an
additional sign constraint. On each edge, the radial component
$g_{ij}=\mathbf F_{ij}\cdot\hat{\mathbf r}_{ij}$ ($g>0$ is repulsion) is replaced by
\begin{equation}
g_{ij}\;\to\;q_iq_j\,\frac{1}{\beta}\ln\!\bigl[1+e^{\beta q_iq_jg_{ij}}\bigr]
\,\phi_\mathrm{env}(r_{ij}),\qquad \beta=100,
\end{equation}
with a smooth envelope $\phi_\mathrm{env}$ along $r$. Thus like charges
repel and opposite charges attract. The constraint adds no parameters. This is done to ensure the model complies with the known physics of charge conservation in topological defects.

\subsection{Training}
The network is trained using a species-balanced Huber loss,
\begin{equation}
\ell=\frac{1}{3}\sum_s
\frac{\sum_{i\in s}w_i H_\delta\left(
\|\hat{\mathbf v}_i-\mathbf y_i\| \right)}
{\max(\sum_{i\in s}w_i,1)},
\end{equation}
where $\hat{\mathbf v}_i$ and $\mathbf y_i$ are the predicted and reference velocities, both in units of displacement per frame (Appendix~\ref{app:tracking}), and $w_i$ denotes the weight of each defect. The loss is averaged equally over the three species, preventing more abundant species from dominating training. The Huber loss $(H_\delta)$ combines squared and absolute errors and it penalizes small prediction errors quadratically and large errors linearly. This makes the training less sensitive to unusually large velocity errors. The threshold $\delta=10$ sets the error above which the loss is linear. Parameters are optimized using the AdamW optimizer.

\section{XY model controls}
\label{app:xy}

\begin{figure}[t]
  \centering
  \includegraphics[width=\columnwidth]{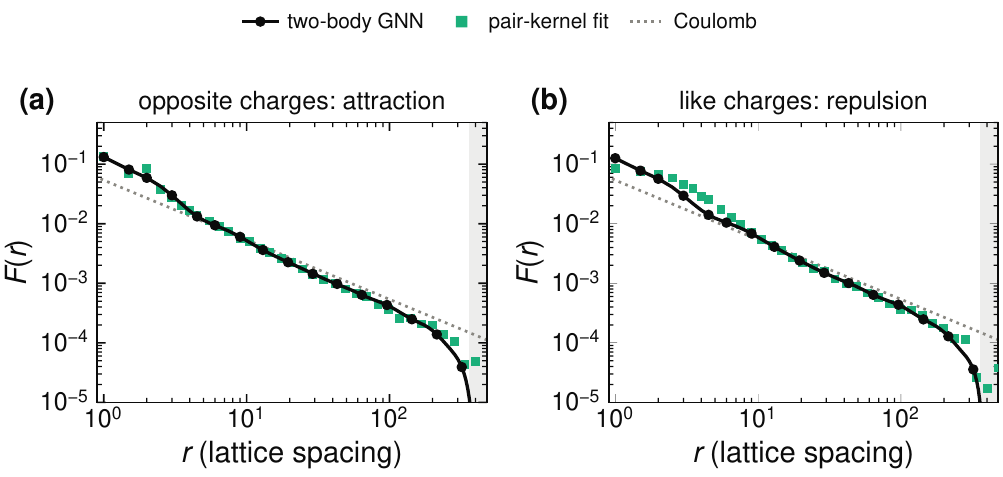}
  \caption{Pair interaction in the XY model. Lines: two-body network
  ($\mu=1$, mean of two copies) evaluated on an isolated pair. Symbols: central
  pair kernels fitted directly to the measured defect velocities. Dashed: $A/r$
  with $A=0.0537$ fitted to the velocities at $10^3\le t\le10^4$. Opposite and
  like charges. Lengths in lattice units, velocities in lattice units per
  iteration.}
  \label{fig:si_xy_pair}
\end{figure}

In Section~\ref{sec:active}, we showed that the pair law fails to describe the active fluid. This failure may reflect genuine many-body effects or limitations of the learning method. To distinguish between these possibilities, we apply the same approach to two XY models with known defect interactions. These are the Yurke model  and a soft-spin XY model.
We first examine whether the two-body network can recover the expected XY interaction. Figure~\ref{fig:si_xy_pair} shows that the two-body network predicts the correct sign for all charge combinations and agrees with directly fitted pair kernels to within $2\%$. The learned interaction decays faster than the Coulomb form $A/r$. This is consistent with the logarithmic friction of XY defects, which leads to an effective interaction of the form $\propto 1/[r\ln(r/R_\mathrm{core})]$.

\begin{figure}[t]
  \centering
  \includegraphics[width=\columnwidth]{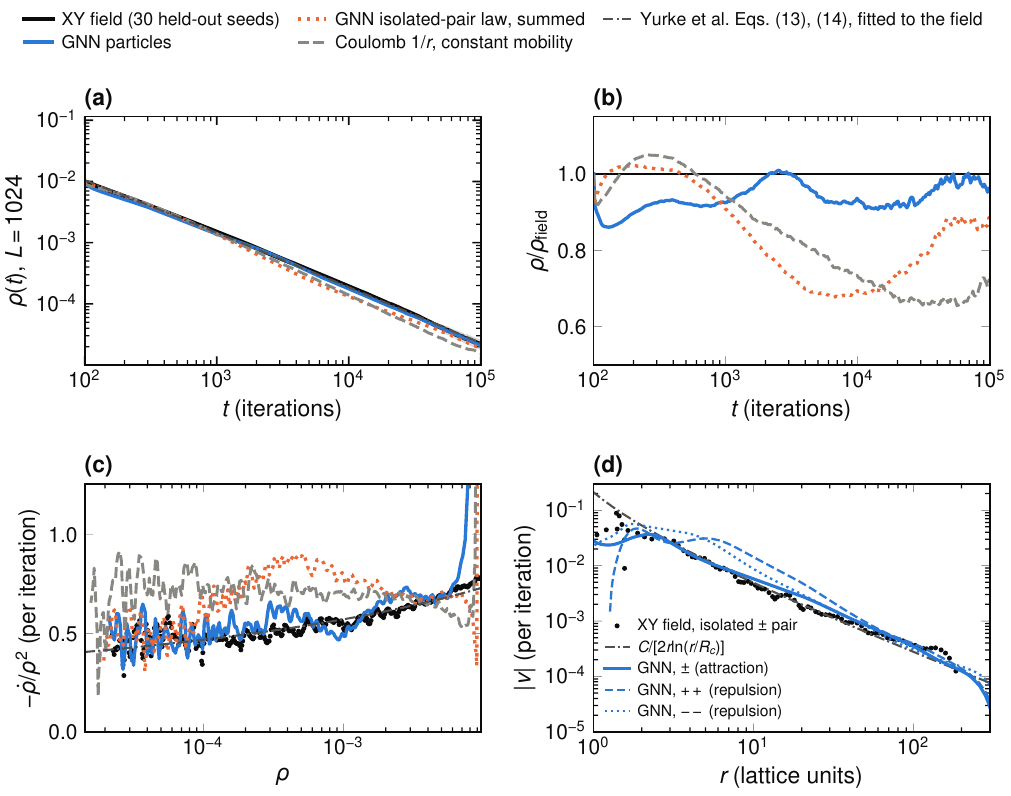}
  \caption{Coarsening of the XY model driven by the full network (30 held-out
  seeds, measured defect noise), compared with the PDE simulation, a sum of
  lone-pair forces of the network, and a Coulomb force with constant mobility.}
  \label{fig:si_xy_coarsening}
\end{figure}

Recovering the pair interaction, however, does not necessarily guarantee that the resulting dynamics will reproduce coarsening. We therefore perform particle simulations using the learned GNNs and compare their predictions with 30 PDE simulations from seeds not used during training. We did this in two separate tests, each with its own trained full network. In the first test (Fig.~\ref{fig:si_xy_coarsening}), the full network reproduces the defect density with a median error of $|\ln(\rho_\mathrm{sim}/\rho_\mathrm{PDE})|=0.075$ and captures the logarithmic correction to coarsening, giving $s=0.100$ compared with $0.089$ in the PDE simulations. The second test is the pair-law comparison of Sec.~\ref{sec:xy} (Fig.~\ref{fig:xy_contrast}). There, the full network gives $E_\rho=0.069$ [Eq.~\eqref{eq:EN}] and $s=0.107$. The two-body network, trained on the same many-defect data, also satisfies the accuracy criterion: its $E_\rho=0.124$ is below the threshold $\max(2E_\rho^\mathrm{full},\,E_\rho^\mathrm{full}+0.05)=0.139$, which we fixed before the test.

In the first test, summing the forces obtained from isolated-pair simulations gives a larger defect-density error of $0.159$ and a weaker coarsening correction of $s=0.054$. A Coulomb interaction with constant mobility produces no measurable correction ($s=-0.003$). These results show that an effective pair law learned from many-defect configurations is sufficient to reproduce coarsening, whereas the interaction measured from an isolated pair is not. The effective law therefore also captures, on average, the influence of the surrounding defects.

We next test whether introducing an explicit mobility improves the two-body description. We multiply the learned pair law by a mobility $\mu(t)$ or $\mu(\rho)$. Both learned mobilities follow Yurke's mean-field prediction, $\propto 1/\ln(\rho_c/\rho)$, to within $4$--$5\%$. However, neither improves the predictions. Both variants reproduce the defect density less accurately ($E_\rho=0.156$ and $0.157$) and give larger errors in the opposite-charge correlations ($\mathrm{RMSE}_\mathrm{opp}=0.142$ and $0.185$, respectively, compared with $0.034$ for the original pair law). This suggests that the spacing dependence is already encoded in the shape of the learned pair interaction, so introducing an additional mobility effectively counts the same dependence twice.

We also test the soft-spin XY model,
\[
\partial_t\psi=\nabla^2\psi+\tfrac{1}{2}(1-|\psi|^2)\psi ,
\]
at $T=0$ using 24 independent runs. In this model, all descriptions, pairwise and many-body, reproduce the coarsening dynamics reasonably well. Directly fitted pair kernels, network-derived kernels, the two-body network and the full network give final defect-density errors of $0.074$, $0.026$, $0.000$ and $0.013$, respectively. They also produce similar errors in the opposite-charge correlations, with $\mathrm{RMSE}_\mathrm{opp}=0.33$--$0.37$ for $r<64$.

Together, these two XY model tests show that the network can recover the underlying pair interactions and that an effective pair law can reproduce the many-defect coarsening dynamics. This suggests that the method does not introduce an artificial many-body contribution. The failure of the pairwise description in the active fluid therefore points to genuine many-body effects. The Yurke model further shows that the relevant interaction is the effective pair law learned from many-defect configurations, rather than the interaction measured from an isolated pair.

\section{Species-resolved structure and composition}
\label{app:species}

\begin{figure*}[t]
  \centering
  \includegraphics[width=\textwidth]{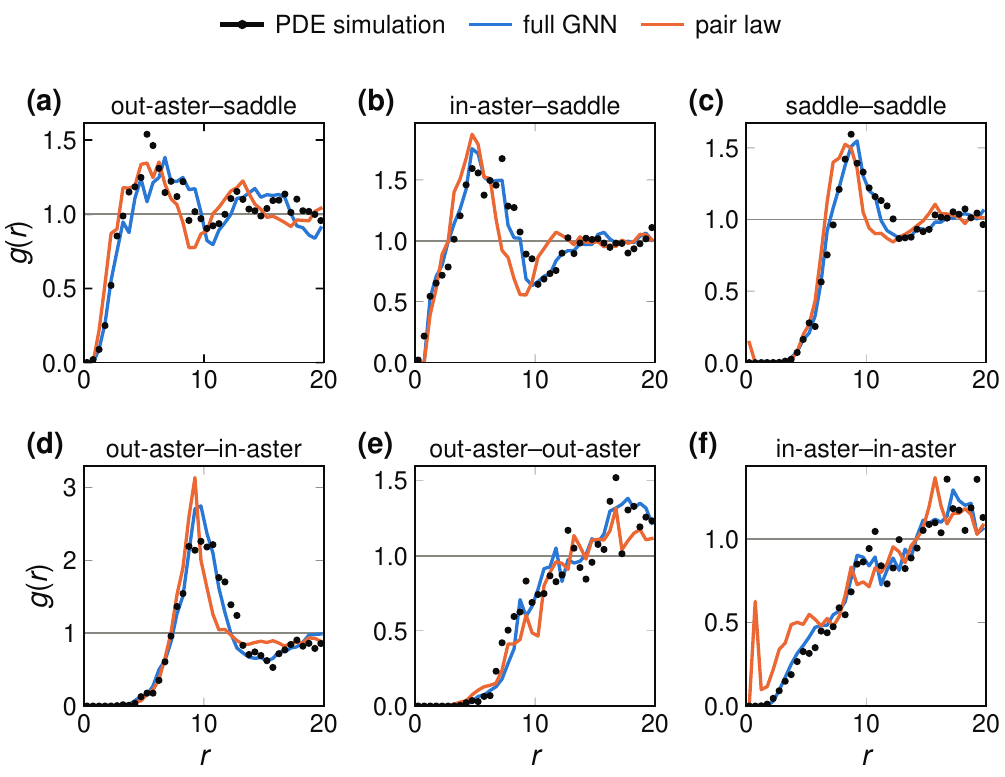}
  \caption{Pair correlation $g(r)$ of the six species pairs at $\zeta=30$. Black symbols: PDE (seeds [\dots]). Blue: full network. Orange:
  two-body network. (a)~out-aster--saddle, (b)~in-aster--saddle,
  (c)~saddle--saddle, (d)~out-aster--in-aster, (e)~out-aster--out-aster,
  (f)~in-aster--in-aster.}
  \label{fig:si_channels}
\end{figure*}

To determine whether the models reproduce the spatial organization of the
different defect species, we calculate the pair correlation function $g(r)$
for all six species pairs. We evaluate $g(r)$ over $0\le r<20$, using bins of
width $0.5$, and pool the data over  all seeds in
Fig.~\ref{fig:active_contrast}. We quantify the difference from the PDE simulations
using
$\chi^2=\sum_k[g_\mathrm{PDE}(r_k)-g_\mathrm{model}(r_k)]^2\Delta r$,
or equivalently
$\mathrm{RMSE}=(\chi^2/20)^{1/2}$, which is the root-mean-square difference over the 40 bins, as in Eq.~\eqref{eq:Eg}.
To account for fluctuations between PDE simulations, we also estimate a
noise floor from the median $\chi^2$ between the PDE correlation function
and those obtained by resampling the PDE seeds with replacement.
Figure~\ref{fig:si_channels} shows the six correlation functions at
$\zeta=30$, while Table~\ref{tab:si_channels} reports the median errors over
all 13 activities. The largest differences between the two models occur in
channels involving in-asters. In the
out-aster--in-aster channel, the pair law overestimates the peak height
($3.13$ compared with $2.26$ in the PDE simulation), while the full network gives
$2.74$. The errors of both models decrease with increasing $\zeta$. We note that, at $\zeta=10$, the full network is not more accurate than the pair law in the out-aster--in-aster channel (RMSE $0.56$ compared with $0.48$).

To test whether the models also reproduce the relative populations of the
two aster species, we measure the out-aster fraction
$\phi=\rho_\mathrm{out}/(\rho_\mathrm{out}+\rho_\mathrm{in})$ at $t=300$. The networks of
Fig.~\ref{fig:active_contrast} were trained again on the data up to
$t=2000$.
For the retrained pair law, $\phi$ at $t=300$ is still close to the PDE value. Its $\phi$ falls later, to $0.08$ at
$t=2000$. Thus both sets underestimate $\phi$, but at different times.
Table~\ref{tab:si_phi} shows that the PDE value increases from $0.38$ at
$\zeta=10$ to $0.46$ at $\zeta=50$, while changing by less than $0.02$
between the two simulated times. Both many-body networks reproduce this fraction
to within a value of $0.025$ at every contractility. In contrast, both two-body networks
systematically underestimate it, by $0.10$--$0.15$ for \textsf{TB-8k} and
$0.13$--$0.17$ for \textsf{TB-16k}.
We also compare different network sizes to determine whether the difference
between the many-body and two-body models is simply a consequence of their
parameter counts. The smaller many-body network, \textsf{c-small}, with
3360 parameters, performs comparably to \textsf{c}: it has slightly lower
errors in five correlation channels and a slightly higher error in the
out-aster--in-aster channel (Table~\ref{tab:si_channels}). It also reproduces
the out-aster fraction equally well. Increasing the size of the two-body
network does not improve its performance. The larger model, \textsf{TB-16k},
has a lower out-aster fraction and larger errors in the in-aster channels;
in particular, its median RMSE in the in--in channel is $1.67$ (median
$\chi^2=55.9$, against $\chi^2=0.53$ for \textsf{TB-8k}), mainly
because of a spurious peak at $r<3$. More broadly, all 14 two-body copies
considered here, spanning three network sizes from $3.6\times10^3$ to
$1.6\times10^4$ parameters, as well as a distilled two-body network and a
reference network (two copies from an earlier training run that started from a
pretrained network), perform worse than all 14 many-body copies (four
architectures, including \textsf{c} and \textsf{c-small}, with three copies each,
and two reference copies) in the
out-aster count and both grouped correlation errors. This indicates that
the difference is not removed simply by increasing the capacity of the
two-body model.

\begin{table}[t]
\caption{Median over the 13 activities of the RMSE of $g(r)$ for each species
pair, and of the noise floor (all in units of $g$). The ratio column gives
$\chi^2(\textsf{TB-8k})/\chi^2(\textsf{c})=(\mathrm{RMSE}_\textsf{TB-8k}/\mathrm{RMSE}_\textsf{c})^2$
of the median values in this table. The ratio for each $\zeta$ has a large spread
(for example $1.6$--$8.5$ for in--sad).}
\label{tab:si_channels}
\begin{ruledtabular}
\begin{tabular}{lccccc}
pair & \textsf{c} & \textsf{c-small} & \textsf{TB-8k} & floor & $\chi^2$ ratio \\
\hline
out--out & 0.136 & 0.123 & 0.134 & 0.087 & 0.97\\
out--in  & 0.200 & 0.226 & 0.357 & 0.091 & 3.18\\
out--sad & 0.122 & 0.108 & 0.173 & 0.070 & 2.02\\
in--in   & 0.097 & 0.089 & 0.163 & 0.071 & 2.83\\
in--sad  & 0.111 & 0.110 & 0.256 & 0.071 & 5.27\\
sad--sad & 0.087 & 0.077 & 0.162 & 0.048 & 3.46\\
\end{tabular}
\end{ruledtabular}
\end{table}

\begin{table}[t]
\caption{Out-aster share $\phi$ at $t=300$ (PDE ($t_0$): PDE at
$t=35.4$). Networks: mean over 3 copies, each re-simulated from the initial
configurations of the 9 training seeds at each $\zeta$ (all seeds at
$\zeta=17$, which was not used in training).}
\label{tab:si_phi}
\begin{ruledtabular}
\begin{tabular}{lcccccc}
$\zeta$ & PDE ($t_0$) & PDE & \textsf{c-small} & \textsf{c} & \textsf{TB-8k} & \textsf{TB-16k}\\
\hline
10 & 0.378 & 0.383 & 0.387 & 0.373 & 0.269 & 0.253\\
15 & 0.401 & 0.404 & 0.399 & 0.390 & 0.251 & 0.236\\
17 & 0.404 & 0.410 & 0.405 & 0.398 & 0.261 & 0.252\\
20 & 0.412 & 0.418 & 0.414 & 0.414 & 0.291 & 0.260\\
25 & 0.427 & 0.443 & 0.435 & 0.430 & 0.316 & 0.281\\
27 & 0.438 & 0.443 & 0.446 & 0.444 & 0.314 & 0.282\\
30 & 0.442 & 0.455 & 0.437 & 0.430 & 0.329 & 0.310\\
32 & 0.441 & 0.452 & 0.439 & 0.431 & 0.331 & 0.298\\
35 & 0.437 & 0.447 & 0.442 & 0.440 & 0.343 & 0.301\\
40 & 0.447 & 0.448 & 0.447 & 0.448 & 0.343 & 0.306\\
45 & 0.449 & 0.463 & 0.462 & 0.447 & 0.331 & 0.309\\
47 & 0.450 & 0.463 & 0.469 & 0.455 & 0.332 & 0.311\\
50 & 0.446 & 0.465 & 0.464 & 0.456 & 0.339 & 0.313\\
\end{tabular}
\end{ruledtabular}
\end{table}

\section{Origin of the pair-law failure}
\label{app:crowd}

This appendix gives the two tests that identify why the pair law gives the
wrong species composition in Sec.~\ref{sec:active}.

\subsection{Effect of a crowd on the approach speed}

We use the held-out seed~10 and every tenth frame. For each defect $i$, the
partner is the nearest defect of opposite charge, at distance $r_1$ and in
the direction $\hat{\mathbf e}_1$. The approach speed is
$v_\parallel=\mathbf v_i\cdot\hat{\mathbf e}_1$, and we keep only defects
with $1\le r_1<2$. The crowd number $k$ is the number of other defects
within $r=3$ of defect $i$. We do not count the partner in $k$. We divide the
measured velocities by the species mobility $\mu_s(t)$
(Appendix~\ref{app:network}). For the networks, we evaluate the velocity at
$\mu_s=1$ on the same PDE frames.

We sort the defects into the bins $k=0$, $k=1$ and $k\ge2$. To remove the
effect of $\zeta$, we average the per-$\zeta$ bin means with the same
$\zeta$ weights in each bin. We use only the values of $\zeta$ where each
bin contains at least 10 defects. These are $\zeta=25$--$50$ for out-asters
and saddles, and $\zeta=30$--$50$ for in-asters. The crowd ratio is
\begin{equation}
R=\frac{\langle v_\parallel\rangle_{k\ge2}}{\langle v_\parallel\rangle_{k=0}}.
\label{eq:crowd_ratio}
\end{equation}

\begin{table}[h]
\caption{Crowd ratio $R$, Eq.~\eqref{eq:crowd_ratio}, of the approach speed
at $1\le r_1<2$. The out-aster bins
contain $2093$, $1335$ and $609$ defects for $k=0$, $1$ and $\ge2$.}
\label{tab:crowd}
\begin{ruledtabular}
\begin{tabular}{lcccc}
Species & PDE & \textsf{c} & \textsf{c-small} & \textsf{TB-8k} \\
\hline
out-aster & $0.43\,$ & $0.49\,$ & $0.53\,$ & $0.98\,$ \\
in-aster  & $1.48\,$ & $1.34\,$ & $1.31\,$ & $1.22\,$ \\
saddle    & $1.41\,$ & $1.31\,$ & $1.31\,$ & $1.76\,$ \\
\end{tabular}
\end{ruledtabular}
\end{table}

Table~\ref{tab:crowd} gives the result. In the PDE data, a crowd decreases
the approach speed of an out-aster to less than half of its isolated value.
Both many-body networks reproduce this decrease. The pair law gives no
decrease ($R\approx1$). For in-asters and saddles, a crowd increases the
approach speed, and the pair law also gives this increase. Thus a sum of
pair forces explains the in-aster and saddle effect, but not the out-aster
effect. The result does not change when we divide $k\ge2$ into $k=2$ and
$k\ge3$. At $\zeta=45$--$50$, where these finer bins contain sufficient
defects, $R_\mathrm{out}=0.47\,[0.25,0.70]$ in the PDE, $0.56$ and $0.60$
for the many-body networks, and $0.98$ for the pair law.

\subsection{Annihilation partners and rates}

For each annihilation in the PDE data and in the model rollouts, we find
the two annihilating defects 30 frames before the event. In $95$--$98\%$ of
the events, these two defects are mutual nearest opposite-charge neighbors.
This fraction is the same in the PDE and in all network families. Three
frames before the event, the fraction is $\approx1.00$. Thus all models
select the correct partners.

This subsection uses the trained networks  with re-simulations up to $t=300$.
The loss rate per defect of species $s$ is $k_s=-\dot\rho_s/\rho_s$, from the
species densities. Because
$\phi=\rho_\mathrm{out}/(\rho_\mathrm{out}+\rho_\mathrm{in})$, $\phi$ stays constant
only if $k_\mathrm{out}=k_\mathrm{in}$. In the PDE,
$k_\mathrm{out}\simeq k_\mathrm{in}\simeq k_\mathrm{sad}$ to within about
$10\%$ (median over $\zeta$ in $t=150$--$300$: $0.0020$, $0.0022$ and $0.0021$),
and this agrees with the nearly constant $\phi$ in Table~\ref{tab:si_phi}. The many-body networks
keep these equal rates. In the window $t=150$--$300$, the pair law gives
$k_\mathrm{out}$ at $1.8$ times and $k_\mathrm{in}$ at $0.75$ times the PDE
value. Thus the out-aster--saddle pairs make $54$--$79\%$ of the pair-law
annihilations, but only $33$--$46\%$ of the PDE annihilations.
In the PDE, this share is lower than $\phi$ at 12 of the 13 values of $\zeta$, on average by $0.05$,
because $k_\mathrm{in}$ is slightly larger than $k_\mathrm{out}$ in this window.
With $82$--$264$ annihilations at each $\zeta$, the largest difference is $2.5$
binomial standard deviations. The pair law
therefore removes out-asters too fast, and this decreases $\phi$.

The pair-law re-simulations are also not charge-neutral. The particle
simulation merges two asters of the same species when they are closer than
$0.5$, and each merge removes one $+1$ charge without a saddle. The
pair law pulls in-asters onto each other: up to $t=300$, each pair-law copy
gives $13$--$28$ in-aster merges at $\zeta=10$ and $48$--$160$ at $\zeta=30$
and $50$, against $0$--$5$ in-aster merges for the many-body networks.
The pair law gives at most one out-aster merge in each run set. Thus the in-aster loss rate of the
pair law includes these merges, and $\rho_\mathrm{sad}>\rho_\mathrm{out}+\rho_\mathrm{in}$
in its re-simulations. The total $\rho(t)$ of the pair law stays close to the PDE
value only up to the end of the training range. For the networks of
Fig.~\ref{fig:active_contrast}, it is $74\%$ too high at $t=10^4$ ($\zeta=30$).

\section{Coarsening at a fixed defect-density}
\label{app:chain}
\begin{figure}[t]
  \centering
  \includegraphics[width=\columnwidth]{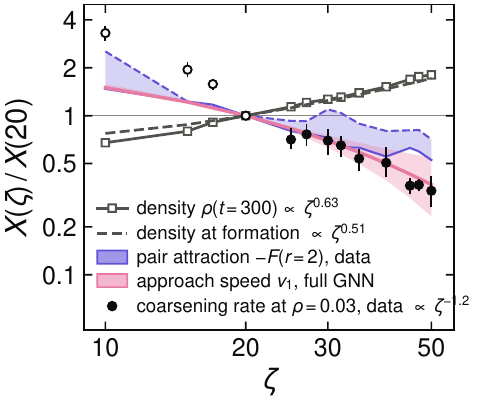}
  \caption{Quantities measured at fixed defect density, relative to their
  values at $\zeta=20$, as a function of activity. (i)~Aster--saddle
  attraction at $r=2$, obtained from model-free pair kernels at fixed mean
  spacing ($5\le\ell\le7$). (ii)~Approach speed predicted by the full network
  on fixed real configurations, with only its $\zeta$ input changed
  (six copies; line, geometric mean; band, range across species).
  (iii)~PDE coarsening rate at $\rho=0.03$.
  }
  \label{fig:chain}
\end{figure}

To determine whether the slower coarsening at higher activity is simply a
consequence of the larger defect population, we compare systems at the same
defect density, $\rho^\ast=0.03$. This also fixes the mean defect spacing
$\ell=1/\sqrt{\rho}$, allowing us to examine how the coarsening rate varies
with activity at a matched density.
We first compare the rate of defect loss,
$-d\ln\rho/dt$, when the systems reach $\rho=0.03$. In the PDE, this rate decreases
from $0.0054$ at $\zeta=25$ to $0.0026$ at $\zeta=50$. A least-squares
power-law fit over the nine activities whose $\rho=0.03$ lies inside the simulated
window ($\zeta\ge25$) gives $\zeta^{-1.23}$, and a fit over all 13 activities
gives $\zeta^{-1.40}$. Figure~\ref{fig:chain} shows the rates relative to their
value at $\zeta=20$, which lies outside this window and serves only as the
normalization. The ratio of the rates at $\zeta=50$ and $\zeta=20$ is $0.34$ , close to the factor $e^{-T}=0.36$ of the swap test below. The swap test uses a different measure: the mean of $\ln\Gamma$ over 30 time units from $\rho\le0.03$. This decrease is not simply a
consequence of the different defect densities, since the comparison is made
at the same $\rho$. 

\section{Weaker interactions, or differences in configuration, age or mobility?}
\label{app:separation}

Defects move and annihilate more slowly at larger $\zeta$. The main text
attributes this to weaker effective interactions. However, the annihilation
rate and the approach speed also depend on the mobility and on the defect
configuration, because $\mathbf v=\mu\mathbf F$. Four other explanations are
therefore possible:
\begin{itemize}
\item[(i)] \emph{Density.} The mean spacing $\ell\sim\rho^{-1/2}$ sets the
  coarsening time scale~\cite{bray1994}, so a different density gives a
  different rate.
\item[(ii)] \emph{Configuration.} At equal density, the nearest-neighbor
  distances, the local coordination and the species composition can change
  with $\zeta$.
\item[(iii)] \emph{Age.} Coarsening is slower at larger $\zeta$, so systems at
  equal density have different ages. If the mobility decreases with time,
  older defects move more slowly under the same force.
\item[(iv)] \emph{Mobility.} Trajectories measure only the product
  $\mu\mathbf F$. A lower mobility thus has the same effect as a weaker force.
\end{itemize}
The matched environment test given below addresses (i) and (ii), and the configuration swap test addresses
(i)--(iii).
\paragraph{Matched environment test.}
To test whether the slowdown at higher activity is caused by changes in defect density or local crowding, we select simulated frames with a fixed defect density. Here we choose frames with defect density $\rho=0.0300\pm0.0005$ and measure the approach speed $u$ of each defect towards its nearest opposite-charge partner. Defects are grouped by their separation $r_1$ from the partner ($1\le r_1<4$) and by whether other defects are present within $r=3$.
The fraction of defects with nearby neighbors remains nearly constant across activities, suggesting that local crowding does not change appreciably. Nevertheless, all three species approach their opposite-charge partners more slowly at higher $\zeta$. The slowdown is particularly strong for saddles, including those without nearby neighbors. This suggests that changes in density and local crowding alone cannot explain the observed slowdown.


\paragraph{Separate swap of configuration, dynamics and age test:}
In the PDE, a change of $\zeta$ changes all factors together. In particle
simulations with the trained GNN, we can change them one at a time. We
start each simulation from a real configuration with $\rho\le0.03$. We take each of
three inputs from $\zeta=20$ or from $\zeta=50$:
\begin{itemize}
\item the starting configuration (s);
\item the dynamics (f): the $\zeta$ input of the network, the concentration
  rule and the noise;
\item the start time (a), which sets the mobility $\mu_s(t)$.
\end{itemize}
For each of the $2^3=8$ combinations, we run nine seeds with four noise
realizations each, for 30 time units. Let $S$ be the set of inputs that we take
from $\zeta=50$. Let $L(S)$ be the mean of $\ln\Gamma$ over the runs, where
$\Gamma=-d\ln\rho/dt$ is the coarsening rate. The total effect is
$T=L(\varnothing)-L(\{\mathrm s,\mathrm f,\mathrm a\})$. A positive $T$ means
slower coarsening at $\zeta=50$.
We split $T$ into three parts with the Shapley value ~\cite{shapley1953}. The part of input $k$ is
\begin{equation}
  \phi_k=\sum_{S\not\ni k}\frac{|S|!\,(2-|S|)!}{3!}
  \big[L(S)-L(S\cup\{k\})\big],
  \label{eq:shapley_si}
\end{equation}
where the sum includes all sets $S$ that do not contain $k$, with the weights
$1/3$, $1/6$ and $1/3$ for $|S|=0$, $1$ and $2$. Thus $\phi_k$ is the decrease of
$\ln\Gamma$ when input $k$ changes from $\zeta=20$ to $\zeta=50$, averaged over
all $3!$ orders of the three changes. The result does not depend on an
arbitrary order or reference point, and the three parts add up exactly to $T$.
The effect of an interaction between two inputs is divided equally between
them.

\begin{figure}[t]
  \centering
  \includegraphics[width=\columnwidth]{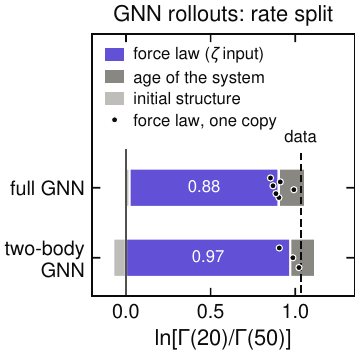}
  \caption{Shapley decomposition [Eq.~(\ref{eq:shapley_si})] of the difference
  $T$ of the log coarsening rate $\ln\Gamma$ at $\rho\le0.03$ between $\zeta=20$
  and $\zeta=50$ into contributions of the starting configuration, the
  dynamics (network $\zeta$ input, concentration rule and noise) and the age
  (which sets the mobility $\mu_s(t)$). Bars: mean over copies; whiskers: range
  of the copies. Dashed line: PDE value $T=1.031$.}
  \label{fig:si_budget}
\end{figure}

The PDE gives $T=1.031$: at the same defect density, the system at $\zeta=50$
loses defects $2.8$ times more slowly. The six many-body network copies give
$T=1.02$--$1.10$. Averaged over the copies, the dynamics contributes
$\phi_\mathrm f=0.88$, the age $\phi_\mathrm a=0.16$ and the configuration
$\phi_\mathrm s=0.02$ (Fig.~\ref{fig:si_budget}). These parts add up to the
mean network value $T\approx1.06$, so the dynamics carries about 83\% of the
slowdown, the age 15\% and the configuration 2\%. For every copy, the 95\%
seed-bootstrap interval (500 samples) of $\phi_\mathrm s$ contains zero, and
that of $\phi_\mathrm f$ lies above $0.64$. The two-body network gives a similar
split ($0.97$, $0.15$ and $-0.08$).

Two caveats apply. First, the configuration part is small only for the total.
For each species it is large and of opposite sign: a configuration from
$\zeta=50$ speeds up the loss of out-asters (contribution $-0.57$ to $-0.71$)
and slows down that of in-asters ($+0.34$ to $+0.41$). Second, the age part
depends on the assumed $\mu_s(t)$, and the dynamics part contains every effect
of the $\zeta$ input, which includes a $\zeta$-dependent level of the mobility.
The decomposition thus identifies the dominant factor within the network model.
It is not a model-independent separation of mechanisms.

\subsection{Summary}
\begin{itemize}
\item \emph{Density and configuration.} At matched defect density, partner
  distance and number of neighbors, all three species approach their partner
  more slowly at larger $\zeta$, and the number of close neighbors does not
  change with $\zeta$. In the networks, the configuration contributes almost
  nothing to the slowdown. Neither factor explains the slowdown.
\item \emph{Age.} Within the mobility model of the networks, the age causes
  about 15\% of the slowdown. This value is uncertain, because the time
  dependence of the mobility is not well determined.
\item \emph{Force and mobility.} The pinned-pair test
  provides evidence that $\zeta$  changes the force itself at fixed geometry
  (App.~\ref{app:pinned}). However, in the crowded system, velocity
  measurements cannot separate the two. We therefore interpret the weakening
  that the pair kernels and the networks show as a reduction of the effective
  interaction $\mu F$, not necessarily of the force alone.
\end{itemize}

\section{Halo field and wall force}
\label{app:halo}

This appendix gives the calculation behind Eqs.~\eqref{eq:halo}--\eqref{eq:net_force}.

\paragraph{Halo field.} Outside the core of a static in-aster, the flux in
Eq.~\eqref{eq:concentration} is zero, so that $D\nabla c=v_0c\,\mathbf p$ with
$\mathbf p=\mathbf p_\mathrm a\equiv-\hat{\mathbf r}$. This gives the halo of
Eq.~\eqref{eq:halo}. Inside the halo, the contractile term of
Eq.~\eqref{eq:polarization} becomes
\begin{equation}
  \zeta\nabla c=h\,\mathbf p_\mathrm a,\qquad
  h(r)=\frac{\zeta v_0}{D}\,c(r) .
  \label{eq:halo_field}
\end{equation}
This term acts on $\mathbf p$ as an external field along the pattern of the
aster.

\paragraph{The halo opposes a rotation of $\mathbf p$.} Away from the cores, we
write $\mathbf p=(\cos\theta,\sin\theta)$ and
$\mathbf p_\mathrm a=(\cos\theta_\mathrm a,\sin\theta_\mathrm a)$. We project
Eq.~\eqref{eq:polarization} onto the direction normal to $\mathbf p$ and
neglect the noise. For a fixed halo, this gives the relaxation
\begin{equation}
  \partial_t\theta=K\nabla^2\theta-h\sin(\theta-\theta_\mathrm a)
  =-\frac{\delta E}{\delta\theta}
\end{equation}
of the energy
\begin{equation}
  E[\theta]=\int\! d^2x\,\Big[\frac K2|\nabla\theta|^2
  +h\big(1-\cos(\theta-\theta_\mathrm a)\big)\Big].
  \label{eq:halo_energy}
\end{equation}
The first term is the elastic energy of the XY model. The second term is zero
when $\mathbf p$ follows the aster pattern, and it is positive for all other
directions. It holds $\mathbf p$ along this pattern over the length
$\lambda_h=\sqrt{K/h}$ of Eq.~\eqref{eq:lambda_h}.

\paragraph{Force on a nearby saddle.} We put a saddle at a distance $d$ from the
in-aster. The aster pattern $\theta_\mathrm a$ is smooth at the saddle. Thus
the deviation $\delta=\theta-\theta_\mathrm a$ must change by $-2\pi$ on each
loop around the saddle. The field term of Eq.~\eqref{eq:halo_energy} opposes
this change. For $\lambda_h(d)\ll d$, the state of lowest energy keeps
$\delta\approx0$ almost everywhere, and the full turn of $\delta$ collects in a
narrow wall.

Across the wall, $\delta=4\arctan e^{x/\lambda_h}$, the kink of the
sine-Gordon equation, where $x$ is the distance normal to the wall. The energy
per unit length of the wall (its tension) is
\begin{equation}
  \sigma=8\sqrt{Kh}=8K/\lambda_h .
  \label{eq:wall_tension}
\end{equation}
The wall starts at the core of the saddle and ends outside the halo, where
$h$ is small. Because $h$ decreases away from the aster, the wall of lowest
energy points directly away from the aster [Fig.~\ref{fig:mechanism}(a)]. For
$\lambda_h\ll\ell_c$,
Eqs.~\eqref{eq:halo}, \eqref{eq:halo_field} and \eqref{eq:wall_tension} give
the energy of the wall,
\begin{equation}
  E_\mathrm w(d)=\int_d^\infty\!\sigma(r)\,dr
  =16\,\ell_c\sqrt{K\zeta v_0c_0/D}\;e^{-d/2\ell_c} .
  \label{eq:wall_energy}
\end{equation}
This energy decreases as $d$ increases. Thus the halo pushes the saddle away
from the aster with the force $F_\mathrm{push}=-\mathrm dE_\mathrm w/\mathrm dd$,
which gives Eq.~\eqref{eq:push}. The push is equal to the tension of the wall
at the saddle. Equation~\eqref{eq:net_force} adds the passive Coulomb pull $2\pi K/d$. It is valid for $\lambda_h\ll d$ and $\lambda_h\ll\ell_c$. It does not include the direct force of $\zeta\nabla c$ on the core.

\section{Pinned defects in the PDE}
\label{app:pinned}

The network measurements suggest that increasing the in-aster halo
weakens the attraction between an in-aster and a saddle. To establish
whether this response originates from the underlying PDE, rather than
from limitations of the learning framework, we measure the defect
forces directly. We first study an isolated pair to identify the
contractility-induced force and its physical origin. We then repeat the
halo perturbation test in real coarsening frames to determine whether
the same mechanism persists in the presence of other defects.

\paragraph{Measuring the constraint force.}
To measure the force independently of defect motion, we fix the
defect positions by fixing the phase of $\mathbf p$ within a disk of
radius $r_\mathrm{pin}$ around each core, while leaving its magnitude
and the concentration $c$ free and allowing the surrounding fields to
relax. We obtain the force on each pinned defect by measuring how
strongly the polarization field tends to change but is prevented from
doing so by the pinning constraint; this quantity is termed the
residual~\cite{peach1950forces,pismen1999vortices}. With $c$ held
fixed, Eq.~\eqref{eq:polarization} describes relaxation under an
effective energy, with $\zeta\nabla c$ acting as an external
field~\cite{chaikin1995}. At steady state, the residual
$\mathbf R=-\delta E/\delta\mathbf p$ vanishes on free sites but
remains nonzero on pinned sites. This residual gives the force
required to hold the defect in place. Displacing the core changes
the imposed phase by $-\partial_i\theta_\mathrm{pin}\,\delta X_i$,
giving
\begin{equation}
\begin{aligned}
  F_i&=-\frac{\partial E}{\partial X_i}
  =-\sum_{\mathrm{disk}}|\mathbf p|\,
  (\mathbf R\cdot\hat{\mathbf e}_\theta)\,
  \partial_i\theta_\mathrm{pin}\,\Delta x^2,\\
  \partial_i\theta_\mathrm{pin}
  &=q\,\frac{(-\Delta Y,\Delta X)_i}{r^2},
\end{aligned}
\label{eq:tweezer}
\end{equation}
where $\hat{\mathbf e}_\theta=(-\sin\theta_\mathrm{pin},
\cos\theta_\mathrm{pin})$. The residual on nearby free sites provides
an estimate of the numerical error. The force is always evaluated with
$c$ held fixed: in the isolated-pair runs, $c$ first evolves to its
steady state, whereas in the real-frame test, $c$ is frozen throughout.
The measurement therefore gives the static force before the
concentration field responds to defect motion, rather than the
resulting velocity.

\paragraph{Isolated pair: contractility-induced force.}
We first consider an isolated in-aster--saddle pair to determine
whether contractility alone can reverse their passive attraction. If
the measured force changes from attraction to repulsion, this
establishes that the reversal can arise from the two-defect interaction
itself, without requiring many-body effects. We place the defects at a
fixed separation in a periodic box and initialize the phase using the
corresponding two-defect configuration. The concentration is
initialized as a concentrated halo around the in-aster in an otherwise
drained box. We then relax the full PDE, increasing $\zeta$ gradually
from zero to avoid nucleating additional defects. At each steady state,
we measure the force on the saddle along the pair axis, normalized by
its value at $\zeta=0$. The force at $\zeta=0$ is attractive. Thus positive values of this ratio indicate attraction and negative values indicate repulsion, independently of the sign convention for $F$.

\begin{figure}[t]
  \centering
  \includegraphics[width=\columnwidth]{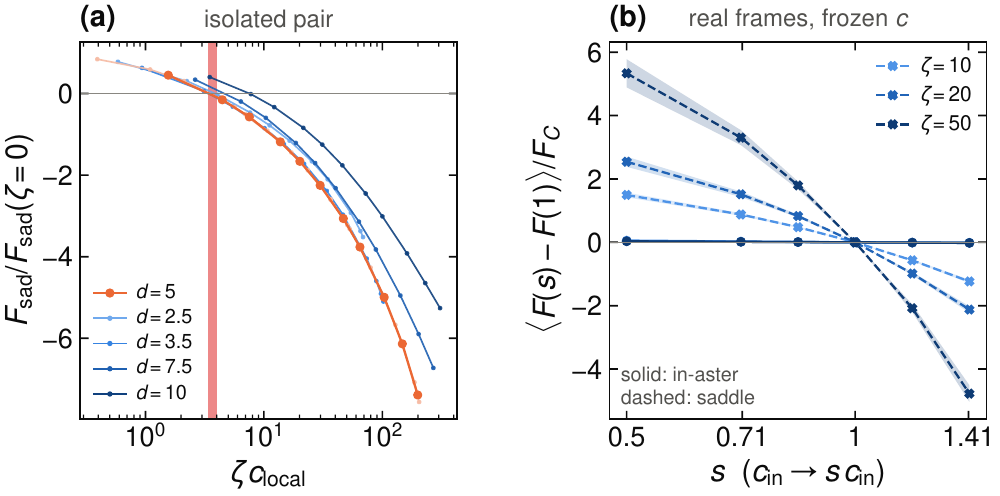}
  \caption{Force on pinned defects in the PDE.
  (a)~Isolated in-aster--saddle pair.
  Saddle force along the pair axis, normalized by its value at
  $\zeta=0$, against $\zeta c_\mathrm{local}$, at $\Delta x=0.5$.
  Orange: $d=5$ (dark) and other halo masses at $d=5$ (light).
  Blue: other distances $d$.
  Negative values indicate repulsion. The red band marks the sign
  change for $d\leq5$ at $\zeta c_\mathrm{local}=3.4$--$4.0$.
  (b)~The $c_\mathrm{in}$ test of Fig.~\ref{fig:mechanism}(b,c),
  using the 514 of the 517 pairs that have a valid $\zeta=0$ reference, from real frames, with frozen $c$ and all
  defects pinned. The halo of one in-aster is scaled by $s$.
  Change in static force, $\langle F(s)-F(1)\rangle$, normalized by
  $F_C=2\pi K/r$, at $\zeta=10$, 20 and 50. In this panel, $F$ is the
  component along the pair axis towards the partner, so $F>0$ is
  attraction. Solid lines and circles:
  in-aster; dashed lines and crosses: saddle. Bands indicate one
  bootstrap standard deviation over 30 frames. A larger halo weakens
  the attraction on the saddle, while the in-aster force remains
  nearly unchanged.}
  \label{fig:si_pinned}
\end{figure}

The attraction weakens with increasing contractility and eventually
becomes repulsive [Fig.~\ref{fig:si_pinned}(a)]. The sign change is
robust across different grid spacings, pinning choices and initial
conditions, with no measurable hysteresis. It occurs at approximately
the same value of $\zeta c_\mathrm{local}$ across different simulation
settings [red band in Fig.~\ref{fig:si_pinned}(a)]. The excess
repulsion is comparable in magnitude to the wall tension predicted by
Eq.~\eqref{eq:push}. Consistent with this interpretation, the saddle
develops a concentrated sector of phase winding facing away from the
in-aster. When the pins are released, the defects move apart. These
results establish that the wall mechanism identified in
Fig.~\ref{fig:mechanism}(a) operates in the full PDE for an isolated
pair.

\paragraph{Real coarsening frames: halo perturbation test.}
The isolated-pair result establishes that contractility can generate
repulsion, but it does not tell us whether the same mechanism
explains the network response in a coarsening system. In particular,
neighboring defects may modify both the background force and the
response to changes in the in-aster halo. We therefore repeat the
$c_\mathrm{in}$ test directly in real
PDE frames. If increasing the halo again weakens the saddle
attraction, this would establish that the network response has a
corresponding physical origin in the PDE.
For each pair, we extract a patch around its midpoint, fix the
polarization at the patch boundary, and pin all defects within it.
We freeze $c$ and modify only the halo around the selected in-aster:
\[
c'=c+(s-1)\,w\,(c-c_\mathrm{bg}),
\]
where $w$ is a smooth spatial window that restricts the perturbation
to the in-aster halo while avoiding neighboring in-asters. We vary
$s$ around unity, relax $\mathbf p$, and measure the forces on the
in-aster and the saddle using Eq.~\eqref{eq:tweezer}. Only converged
configurations without changes in defect density are included.

We first check that the method reproduces the expected forces in
isolated and passive configurations, and that the measured force
changes are insensitive to numerical precision, patch size and
relaxation time.

\paragraph{Real coarsening frames:}
The main question is whether the halo-induced force response observed
in the isolated pair survives in the many-defect environment. We
therefore examine how the forces on the two defects change as the
in-aster halo is varied [Fig.~\ref{fig:si_pinned}(b)].

Increasing the in-aster halo weakens the static attraction on the
saddle at all values of $\zeta$, with a stronger response at higher
$\zeta$ [dashed lines in Fig.~\ref{fig:si_pinned}(b)]. This agrees with
prediction (ii) of Sec.~\ref{sec:mechanism} for the static force in the PDE,
without the networks. Almost all of the change in the
closing force is carried by the saddle, while the in-aster force
changes very little [solid lines in Fig.~\ref{fig:si_pinned}(b)].
The network response is also dominated by the saddle, but there the
in-aster carries a larger part of the change than in the PDE. Since $c$ is frozen here, the in-aster
does not experience halo-mediated drag.

The wall-induced push is also weaker in real coarsening frames than
for an isolated pair. Even at zero contractility, the mean attraction
is reduced by neighboring defects, and some pairs are already
repulsive. At finite contractility, the push substantially reduces the
attraction, but the mean static force remains weakly attractive.
A considerable fraction of pairs, however, are repulsive. This
shows that the isolated-pair force cannot be directly transferred
to the many-defect environment.

Finally, the phase winding around the saddle becomes increasingly
concentrated in the sector facing away from the in-aster as the halo
grows. This provides further evidence for partial wall formation,
although the wall is weaker than in the isolated-pair case.



Overall, the pinned-defect measurements establish that the
network response has a direct counterpart in the PDE: increasing
the in-aster halo weakens the static attraction, with the response
dominated by the saddle and accompanied by partial wall formation.
However, these measurements concern static forces at frozen $c$
and do not directly determine defect velocities.

\end{document}